\documentclass[%
 reprint,
 superscriptaddress,
 amsmath,amssymb,
 aps,
]{revtex4-2}

\usepackage{graphicx}% Include figure files
\usepackage{dcolumn}% Align table columns on decimal point
\usepackage{bm}% bold math
\usepackage{float}
\usepackage{braket}
\usepackage{xcolor}

\usepackage{orcidlink}

\begin{document}
\raggedbottom

\preprint{APS/123-QED}

\title{Spin-based readout of the mechanical motion of a levitated ferromagnet}

\author{Robert Smit\,\orcidlink{0000-0003-2576-4851}}
\thanks{These authors contributed equally to this work and share first authorship.}

\author{Martijn Janse\,\orcidlink{0000-0002-3877-9019}}
\thanks{These authors contributed equally to this work and share first authorship.}

\author{Eli van der Bent\,\orcidlink{0009-0001-4270-8221}}
\author{Richard Wagner\,\orcidlink{0009-0009-8251-4462}}
\author{M. Luisa Mattana\,\orcidlink{0009-0003-1793-0378}}
\author{Bálint Bosman\,\orcidlink{0009-0006-6913-8739}}

\author{Bas Hensen\,\orcidlink{0000-0003-1754-6029}}
\email{hensen@physics.leidenuniv.nl}
\address{Leiden Institute of Physics, Leiden University, P.O. Box 9504, 2300 RA Leiden, The Netherlands}

\date{\today}

\begin{abstract}
Coupling mechanical oscillators to quantum spins, such as nitrogen-vacancy (NV) centers in diamond, provides a promising route toward spin-based sensing, control, and preparation of macroscopic mechanical systems in non-classical states. Levitated ferromagnetic particles are particularly promising in this context, combining environmental isolation with strong magnetic dipole interactions. Here, we explore a proof-of-principle system to examine the interaction between a spin ensemble and a levitated magnet. We demonstrate spin-based readout of the mechanical motion of a levitated $250~\mu$m ferromagnetic cube confined in a magnetic Paul trap. The position-dependent magnetic field couples to an NV spin ensemble in a nearby bulk diamond, transducing mechanical displacement into changes in NV fluorescence. We characterize this coupling through spatially resolved optically detected magnetic resonance (ODMR) spectra, quantitatively reproduced by numerical simulations. Resonant excitation of a translational eigenmode is detected through spin-dependent fluorescence and independently verified by optical reflection. Interestingly, mechanical motion remains detectable without microwave driving of the spins due to transverse-field-induced mixing of the spin states. These results demonstrate spin-based, non-contact readout of the motion of levitated ferromagnets and, upon miniaturization, provide a route toward spin-based cooling and zero-point-motion-resolved detection.
\end{abstract}

\maketitle

\section*{\label{sec:level1}Introduction}
Hybrid spin-mechanical systems combine the long coherence times of electron or nuclear spins with the comparatively slow dynamics exhibited by many mechanical resonators, enabling sensitive quantum control and readout of mechanical motion through the spin degree of freedom~\cite{perdriat_spin-mechanics_2021}. The study of these systems has already resulted in applications in quantum transduction~\cite{ovartchaiyapong_dynamic_2014, shandilya_optomechanical_2021}, quantum sensing~\cite{arcizet_single_2011,kolkowitz_coherent_2012}, motion control~\cite{schmid_coherent_2022, perdriat_spin-dependent_2025, fedele_coupling_2025}, and, particularly in the last decade, in levitated systems~\cite{neukirch_multi-dimensional_2015, hoang_electron_2016, hsu_cooling_2016, delord_ramsey_2018, delord_spin-cooling_2020, pellet-mary_magnetic_2021, perdriat_angle_2022, voisin_nuclear_2024, perdriat_rotational_2024, nayak_spin_2026}. In these studies, the nitrogen-vacancy (NV) center in diamond has played a leading role, thanks to its structural rigidity, room-temperature operation, strong fluorescence, and long coherence of the electron spin~\cite{doherty_nitrogen-vacancy_2013}. 

In levitated systems, spin-mechanical coupling has been proposed as a means of generating quantum superpositions of the translational and rotational degrees of freedom of massive particles, enabling tests of quantum mechanics at increasingly large mass scales~\cite{yin_large_2013,scala_matter-wave_2013,zhou_catapulting_2022,marshman_constructing_2022,rusconi_spin-controlled_2022, elahi_diamagnetic_2025,xiang_magnetic_2026}. In these experimental proposals, the mechanical state of the particle is coherently controlled via spin-dependent forces or torques, while levitation provides the necessary mechanical isolation from the environment. NV center spins offer an interface with which a quantum state can be coherently transferred to the mechanical oscillator~\cite{gonzalez-ballestero_levitodynamics_2021}, while enabling optical initialization and readout as well as microwave control of the spin state. 

Spin-mechanical coupling can be realized through the interaction between an external magnetic field and NV center spins embedded within a mechanical oscillator. For example, a levitated diamond in an electric Paul trap has been motion-cooled with detuned microwaves~\cite{delord_spin-cooling_2020}, and levitated nanodiamonds have been spun up to 20 MHz rotational frequency by coherent driving of the spins~\cite{jin_quantum_2024}. Alternatively, the NV center spin can be coupled to the magnetic dipole of a mechanical oscillator through the dipole-dipole interaction, as is realized for a single NV center spin interacting with a levitated micromagnet~\cite{gieseler_single-spin_2020}. 

In this work, we levitate a ferromagnet in a magnetic Paul trap in the vicinity of a bulk diamond containing an ensemble of NV center spins, similar to the proposed experiment in~\cite{huillery_spin_2020}. The use of the magnetic Paul trap allows for excellent control and scalability of the trapping parameters, and a high angular stability due to magnetic dipole alignment, without the need for cryogenic conditions. We demonstrate that an ensemble of spins can be used to read out the mechanical motion of the levitated magnet. Our measurements and theoretical model show that this readout can be done either with or without a microwave (MW) tone. Moreover, we propose a route of miniaturization required to sufficiently increase spin-mechanical coupling to resolve the zero-point motion of the levitated magnet.

\begin{figure*}
    \centering
    \includegraphics[width=\textwidth]{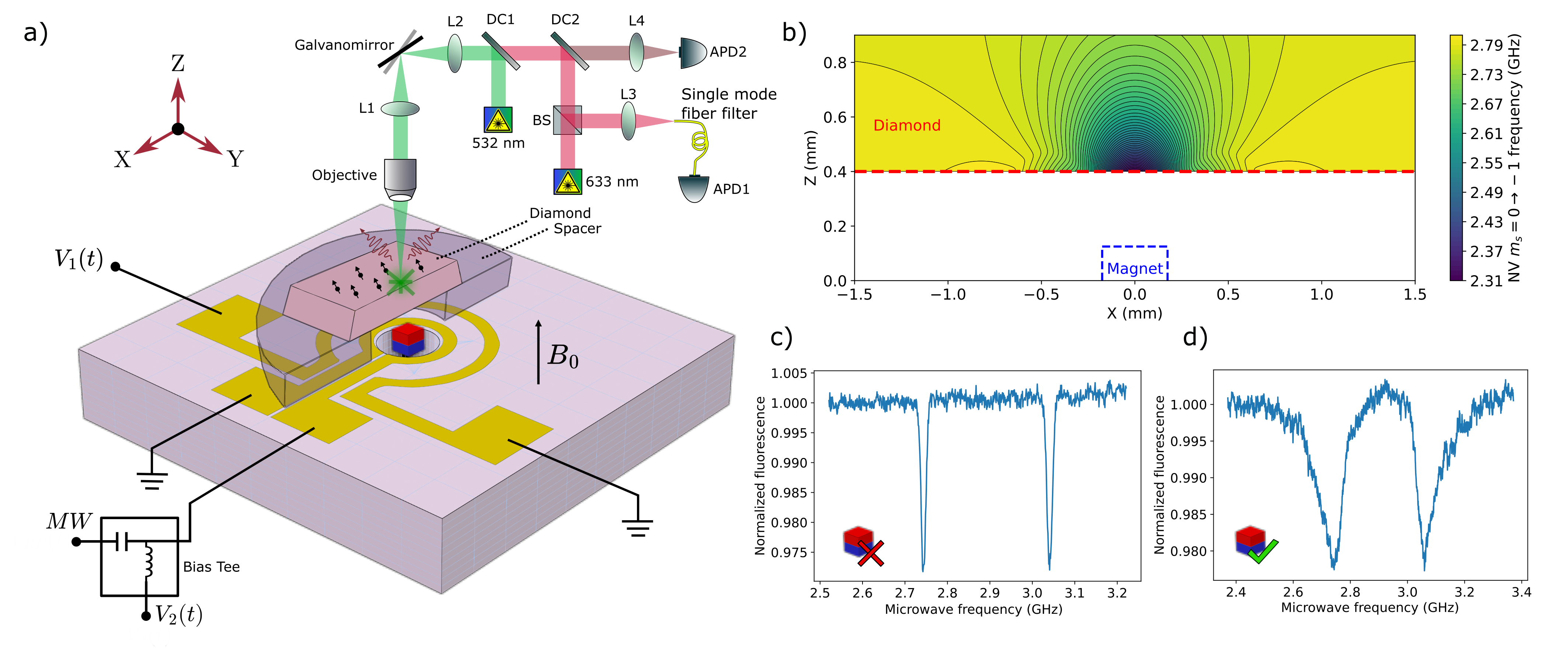}
    \caption{
    \textbf{Integration of spin-based readout with a magnetic Paul trap.}
    \textbf{a)} Schematic of the measurement setup. The spins are optically excited with the green laser. The motion of the magnet is detected with either fluorescent signal from the NV centers or the reflected HeNe laser.    
    \textbf{b)} Spatial variation of the transition frequency from the $m_s = 0$ to $m_s = -1$ spin state for the total static magnetic field profile in the $XZ$-plane centered around the magnet, excluding the weak trap field and oscillations of the magnet. The red dashed line indicates the bottom surface of the diamond. 
    \textbf{c)} ODMR signal measured for finite static magnetic field $\vec{B}_0$, without a levitating magnet.
    \textbf{d)} ODMR signal measured for finite static field $\vec{B}_0$ and with a levitating magnet with field $\vec{B}_m$.
    }
    \label{main-setup}
\end{figure*}

\section*{\label{sec:level2}Methods}
The magnetic Paul trap is printed on the surface of a circuit board and its properties are described in detail in~\cite{janse_characterization_2024}. The levitated NdFeB ferromagnet is cubic with side lengths of 250 $\mu$m (total weight $\sim$ 100 $\mu$g) and is trapped within an enclosure between the PCB and the diamond. To accommodate space for the magnet, a spacer of 400 $\mu$m is placed between the PCB surface and the diamond, shown in Fig. \ref{main-setup}a. The single-crystal diamond (DNVB-1 (100), Element Six) possesses a homogeneous NV concentration of 300 ppb, distributed equally among four crystallographic orientations. 

The NV center ensemble is excited with a 532 nm laser (Cobolt Samba 100) in a confocal setup and mapped with a galvanomirror (Newport FSM-300). The excitation light is focused onto the diamond with a long working distance objective (Mitutoyo M Plan Apo 10x, NA = 0.28). The fluorescence is collected back and diverted to a detection path by a dichroic mirror. The collected light is then focused onto a single mode fiber for spatial filtering and guided to a single-photon counter (PerkinElmer SPCM-AQR-15). In the inner loop, in addition to the AC trapping current, a MW tone is injected through the use of a bias tee. This MW tone is filtered out after the loop by an additional bias tee. The base MW signal is provided by a MW source (R$\&$S SGS-100a) with built-in pulse modulation, and is then amplified (AR 10S1G4A) before it travels into the PCB. Measurements are done both with continuous wave and pulsed MW signals. A 633 nm HeNe laser (Uniphase 1100 Series) was added to independently probe the motion of the magnet. The light reflected from the magnet is diverted with another dichroic and detected by a separate single-photon counter of the same brand. All synchronous operations and acquisitions are performed through an ADwin Gold DAQ system. 

To verify the experimentally observed response of the spin ensemble to the magnetic field of the oscillating magnet and the static aligning field, we constructed a numerical model. The model generates an ensemble of spins randomly sampled according to the spatial intensity distribution of a propagating Gaussian laser beam, where each spin is aligned with one of the four crystallographic axes. Each spin is modeled as a three-level spin system $m_s = \{0,\pm1\}$ with an effective green-laser polarization rate, as well as relaxation ($T_1)$ and dephasing ($T_2^*$) times. For every spin, we diagonalize the static spin Hamiltonian to account for spin-mixing effects and solve the driven Hamiltonian using the rotating wave approximation. Using a master equation approach, we then calculate the steady-state density matrix to obtain the fluorescence signal for each spin. Finally, we average over the optically sampled NV center spins to obtain the total signal, thereby taking into account inhomogeneous broadening due to spatial variation of the magnetic field over the diamond. The underlying numerical model is described in more detail in the Supplementary Information (see SI, Section I).

\begin{figure*}[!htbp]
    \centering
    \includegraphics[]{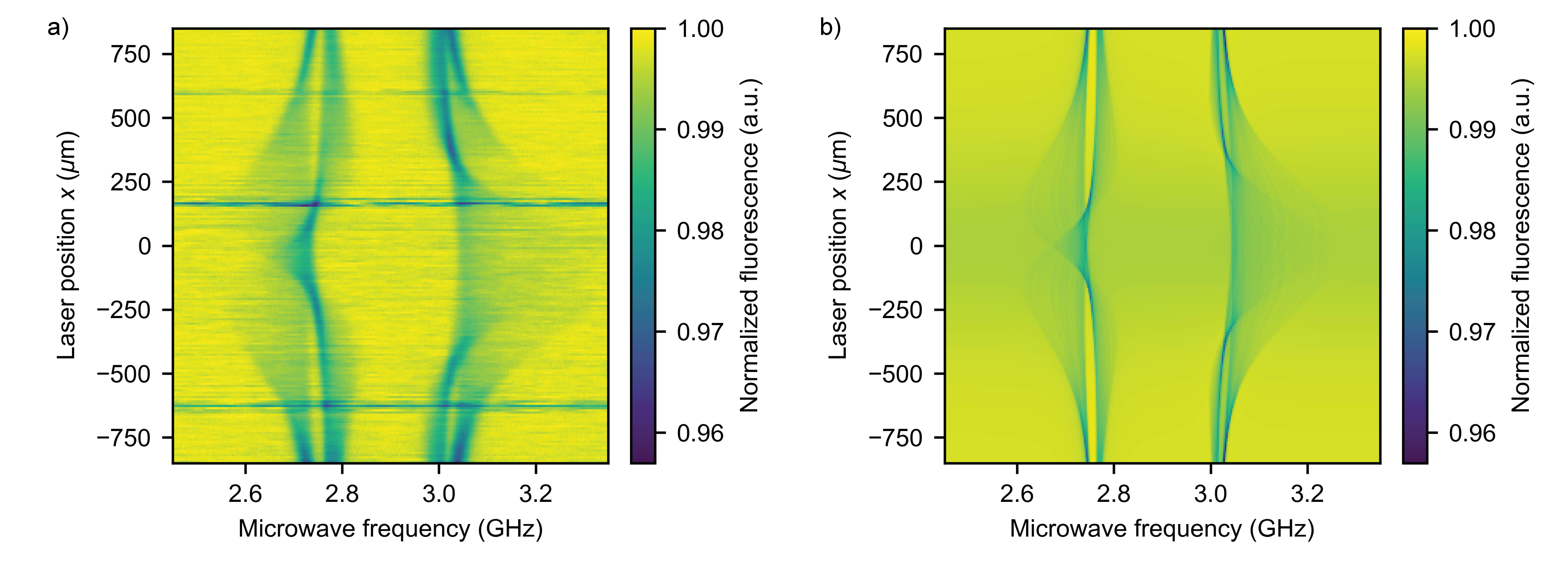}
    \caption{\textbf{Effect of the local magnetic field on the ensemble ODMR.}
    \textbf{a)} Measured fluorescence as a function of the MW frequency and the laser focal spot position on the diamond along the $X$-axis.    
    \textbf{b)} Simulated fluorescence as a function of the MW frequency and the laser focal spot position along the $X$-axis, using a numerical model (see SI, Section I). The $B_0$-field and $\ket{0}$-state-population-to-fluorescence conversion factor $\beta_\text{fl}$ of the ODMR signal were fitted to the experimental data in Panel (a), yielding the values $B_0 = 8$ mT and $\beta_\text{fl} = 42\%$ (see SI, Section I.C-D). The distance along the $Z$-axis between the center of mass of the levitated magnet and the bottom surface of the diamond, which best reproduced the experimental data in Panel (a), was estimated to be $d \approx 500~\mu$m (see SI, Section I.F). In both panels, the center of mass of the magnet was positioned at $y=0$.
    }
    \label{main-odmr-linescan}
\end{figure*}

\section*{Results}

\subsection{\label{sec:level1}Spin coupling to magnetic field}
The magnetic Paul trap operates by counter-propagating AC currents, $I_1$ and $I_2$ both at frequency $f_\text{trap}$, in two concentric loops, producing oscillating magnetic fields that create a three-dimensional time-averaged pseudopotential in which a ferromagnet can be stably trapped. Aside the oscillating trap field $\vec{B}_1$, there is a static $\vec{B}_0$ field imposed to align the magnetic dipole of the ferromagnet to accommodate stable levitation. The set of two coils, with DC currents $I_\text{top}$ and $I_\text{bottom}$, that produce the static $\vec{B}_0$ field have an inner diameter of 16 mm, height of 8 mm and contain 835 windings. The large diameter of the coils with respect to the trap size (1.4 mm for the inner loop) ensures that the static field is nearly homogeneous across the diamond. Furthermore, the relative currents of the two coils can be tuned to control the levitation height of the ferromagnet and provides control over the coupling. 

The diamond of cut (100) presents four subpopulations of NV centers, which constitute their own frames of reference ($X'$-, $Y'$-, and $Z'$-axis), as opposed to the laboratory frame ($X$-, $Y$-, $Z$-axes) defined in Fig. \ref{main-setup}. To transform the magnetic field in the laboratory frame to the frame of the four possible NV spin subpopulations, we use a rotation matrix $R_i$ (see SI, Section I.A). The energies of the spin states, as a function of the magnetic field, are then given by the Hamiltonian of the NV center: 
\begin{equation}
\frac{H_i}{\hbar} = DS_{Z'}^2 + \gamma_e R_i (\vec{B_0}+\vec{B_1} + \vec{B_m}) \cdot \vec{S}',
\label{hamiltonian}
\end{equation}
where $D=2.87$ GHz denotes the zero-field splitting, $\gamma_e = 28$ GHz/T the electron gyromagnetic ratio, and $S'$ the spin operator in the local NV frame. The total magnetic field is given by the sum of the static field $\vec{B}_0$, the trap field $\vec{B}_1$, and the field generated by the magnet itself $\vec{B}_m$. The projection of the total field onto the spin operators $\vec{S}'$ accounts for spin-level mixing by off-axis field components.

\begin{figure*}[!hbtp]
    \centering
    \includegraphics[width=0.8\textwidth]{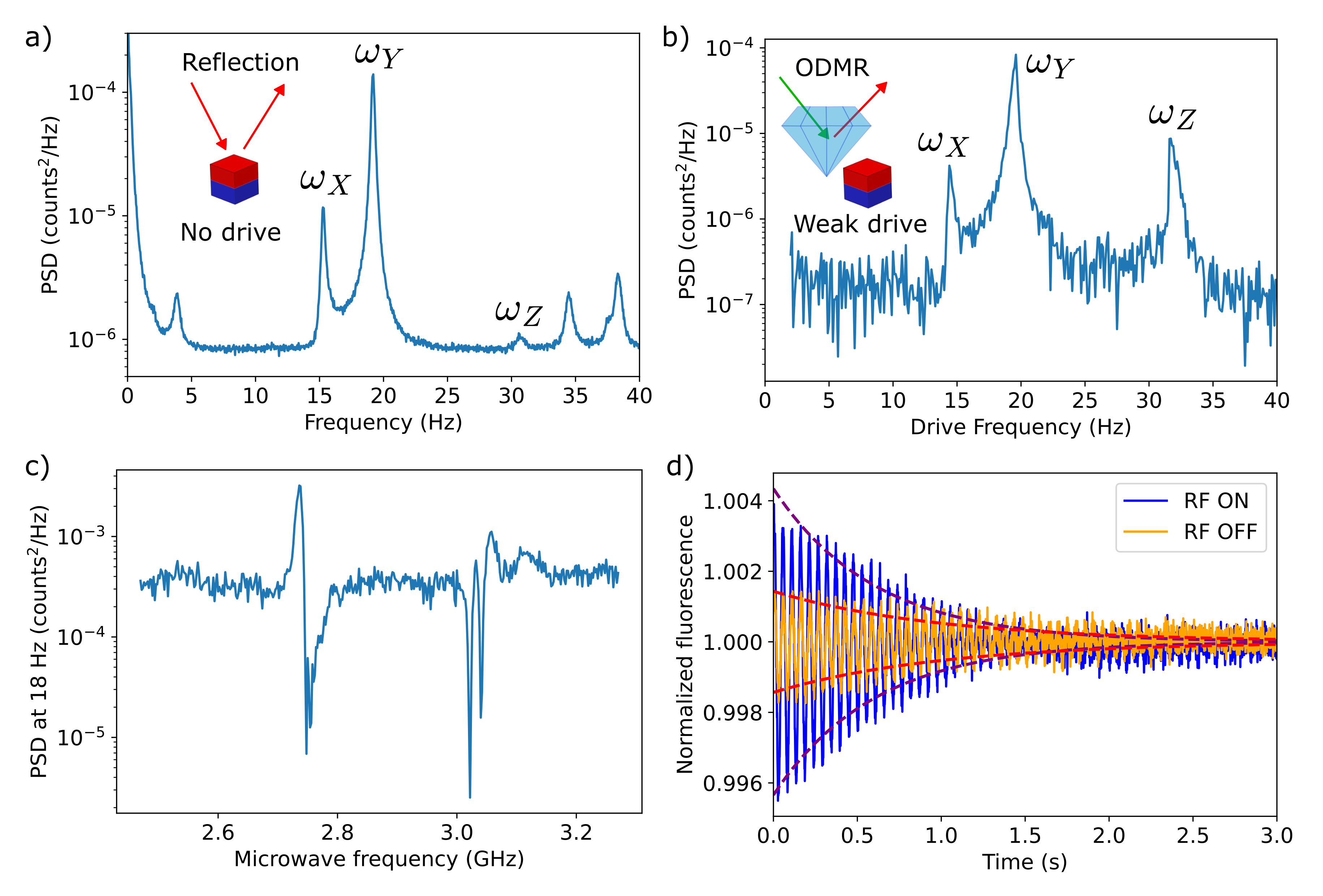}
    \caption{
    \textbf{Spin-based readout of translational eigenmodes.}
    \textbf{a)} Power spectral density of reflected HeNe laser power from the magnet, showing the undriven translational eigenmodes. 
    \textbf{b)} Spin-assisted lock-in readout of weakly driven eigenmodes. The fluorescence from the ensemble of NV centers is measured while the MW frequency is detuned from the spin transition, such that the change in fluorescence signal as a function of MW frequency is maximal. We sweep the frequency of a weak driving tone, record the ensemble fluorescence time trace and extract the spectral density magnitude at the driving frequency in post-processing. The extracted amplitude grows linearly with the magnitude of the driving field (see SI, Section IV). The response to the driving field is close to zero when the drive frequency is off-resonant from the translational eigenmodes, confirming that the driving field itself does not affect the fluorescence. 
    \textbf{c)} The center of mass eigenmode along the $Y$-axis, $\omega_Y$, is mechanically driven with a fixed amplitude, while the power spectral density (PSD) amplitude at the corresponding MW frequency is recorded. 
    \textbf{d)} The mechanical drive is applied for two seconds and then switched off at $t=0$ s. The fluorescence time trace is subsequently recorded for 100 repetitions, both with and without the MW tone, resulting in a ringdown curve.
    }
    \label{main-FFT-signal}
\end{figure*}

The symmetry of the (100) diamond ensures that a magnetic field pointing along the laboratory $Z$-axis (axis normal to the plane of the PCB), equally splits all four NV populations. An angle of the field with either the $X$- or $Y$-axis reduces this symmetry to only two of the four NV populations. The splitting of the NV ensemble levels is probed optically by resolving changes in their fluorescence as function of a MW frequency applied to the inner loop of the trap (optically detected magnetic resonance, ODMR). Indeed, in the ODMR spectrum, we find only two transitions in the NV ensemble (for the $m_s =\pm1$ spin levels) when the two coils producing the $\vec{B}_0$ field along the $Z$-axis are turned on (see Fig. \ref{main-setup}c, and SI, Section I.A). 
%Apart from the static field $B_0$, 
Eqn. \ref{hamiltonian} is generalized for the linear combination of all fields present when the trap is turned on and the magnet is levitating. When the trap is on, the inner and outer coils produce opposite time-varying fields $B_1 (\vec{r},t)$. These opposing fields nearly cancel in the trap center but a finite residual field remains. Using ODMR, we measure a mean field strength of approximately 0.44 mT in the nearby diamond (see SI, Section II). The magnetic field imposed by the levitating magnet $B_m(\vec{r},t)$ is much stronger than the trap field and exhibits a time variation due to the motion of the magnet, increasing the ODMR linewidth. However, the magnet's close proximity to the diamond as compared to its diameter, introduces an even stronger broadening due to the strong magnetic field gradient. In Fig. \ref{main-setup}b, we show that the gradient of the imposed field of the magnet, treating it as a static field, leads to a distribution of transition frequencies $f_\pm$ (between the $m_s=0$ and $m_s=\pm1$ spin states) obtained by numerically calculating the total field strength and diagonalizing the Hamiltonian in Eqn. \ref{hamiltonian}.

The readout of the NV ensemble is performed by focusing a $\lambda=532$ nm laser spot into the diamond. The incident Gaussian beam has a $1/e^2$ intensity diameter of $1.2$ mm at the back aperture of the objective, substantially underfilling the nominal pupil diameter of $11.2$ mm. This results in a beam waist of $w_0 \approx 5.6~\mu$m, and a Rayleigh length of $z_R \approx455~\mu$m inside the diamond. Consequently, the laser intensity is distributed over an extended axial region (along the $Z$-axis) rather than being confined to a narrow focal volume (see SI, Section I.E), even more so due to the large index of refraction of diamond. This is indeed observed in the ODMR spectrum taken at the center position of the diamond, i.e. directly above the magnet. When the magnet is in the trap, we observe two resonances in the ODMR spectrum with a long tail towards lower (higher) frequencies for the $m_s =0$ to $m_s=-1$ ($m_s=+1$) transition (see Fig. \ref{main-setup}d). The strong asymmetry in the ODMR resonances indicates that we observe spins throughout an extended focal volume, despite the spatial filtering we apply using a single mode fiber.

To examine the dependence of the ODMR spectrum on the laser spot position, we performed a line scan of the laser focal spot along the $X$-axis at a fixed focusing depth. The resulting heatmap shown in Fig. \ref{main-odmr-linescan}a displays that a laser beam centered on the magnet ($x=y=0$) shows most substantial broadening, as expected from contributions of spins that are closest to the magnet. For large $|x|$, the ODMR spectrum approaches a symmetric distribution of the $f_\pm$ transition frequencies of width $\gamma_e B_0$ around the zero-field splitting $D$. However, there is still a finite $\vec{B}_m$ resulting in four distinct ODMR resonances (instead of only two for $\vec{B}_m = 0$). For smaller $|x|$, the distributions of $f_\pm$ are not symmetric around $D$ due to nonlinear Zeeman interactions for a finite transverse field due to the non-zero angle between the magnetic field and the NV axes (see SI, Section I.A). We see that the $f_+$ transition shifts more strongly as a function of magnetic field than the $f_-$ transition. 

Using our numerical model, we reproduce our experimental results by simulating an ensemble of spins randomly sampled according to the spatial intensity distribution of a propagating Gaussian laser beam translated along the $X$-axis, shown in Fig. \ref{main-odmr-linescan}b (see SI, Section I for model details). The experimental data in Fig. \ref{main-odmr-linescan}a are accurately reproduced by the model. We note that the magnet's remanent field $B_r$ and the distance $d$ between the magnet's center of mass and the diamond bottom surface are not independent variables, producing similar resonance frequencies for a scaling of approximately $B_r/d^3$. However, the resulting spectral broadening is different. Taking our best guess for $d \approx 500~\mu$m, we estimate $B_r \approx 0.51$ T (see SI, Section I.F for the simulation results for different combinations of $B_r$ and $d$). We further note that the simulation assumes an ideal propagating Gaussian beam, with its waist and Rayleigh length estimated from the optical parameters (see SI, Section I.E), and does not take into account internal reflections, expected for a high-index interface. This could contribute to additional broadening in the experimental data relative to the simulation.

\subsection{\label{sec:level1}Spin-motion coupling}
The magnet's motion in the magnetic Paul trap is characterized by six mechanical eigenmodes, $\omega_m$ in general for all degrees of freedom, of which three are center of mass (COM) displacements along the corresponding trap axes ($\omega_X,\omega_Y,\omega_Z$) and three are rotations ($\omega_\alpha,\omega_\beta,\omega_\gamma$), of which the latter two are librations along the $\vec{B_0}$ field. The motion of the magnet leads to a corresponding oscillation of the transition frequencies $f_\pm$ of the NV center spin. In first-order approximation, the shift is proportional to the amplitude $\Delta B(\omega_m)$ of the mechanical motion-induced change of the local magnetic field, leading to shifts on the order of $\Delta f_\pm \propto \gamma_e\Delta B(\omega_m)\cos(\Theta)$, where $\Theta$ is the angle between the field direction and the NV axes $\hat{n}_i$. This linearity quickly breaks down when the angle $\Theta$, or magnetic field $B(\omega_m)$, are sufficiently large (see SI, Section I.A). 

\begin{figure}[!t]
\centering
\includegraphics[]{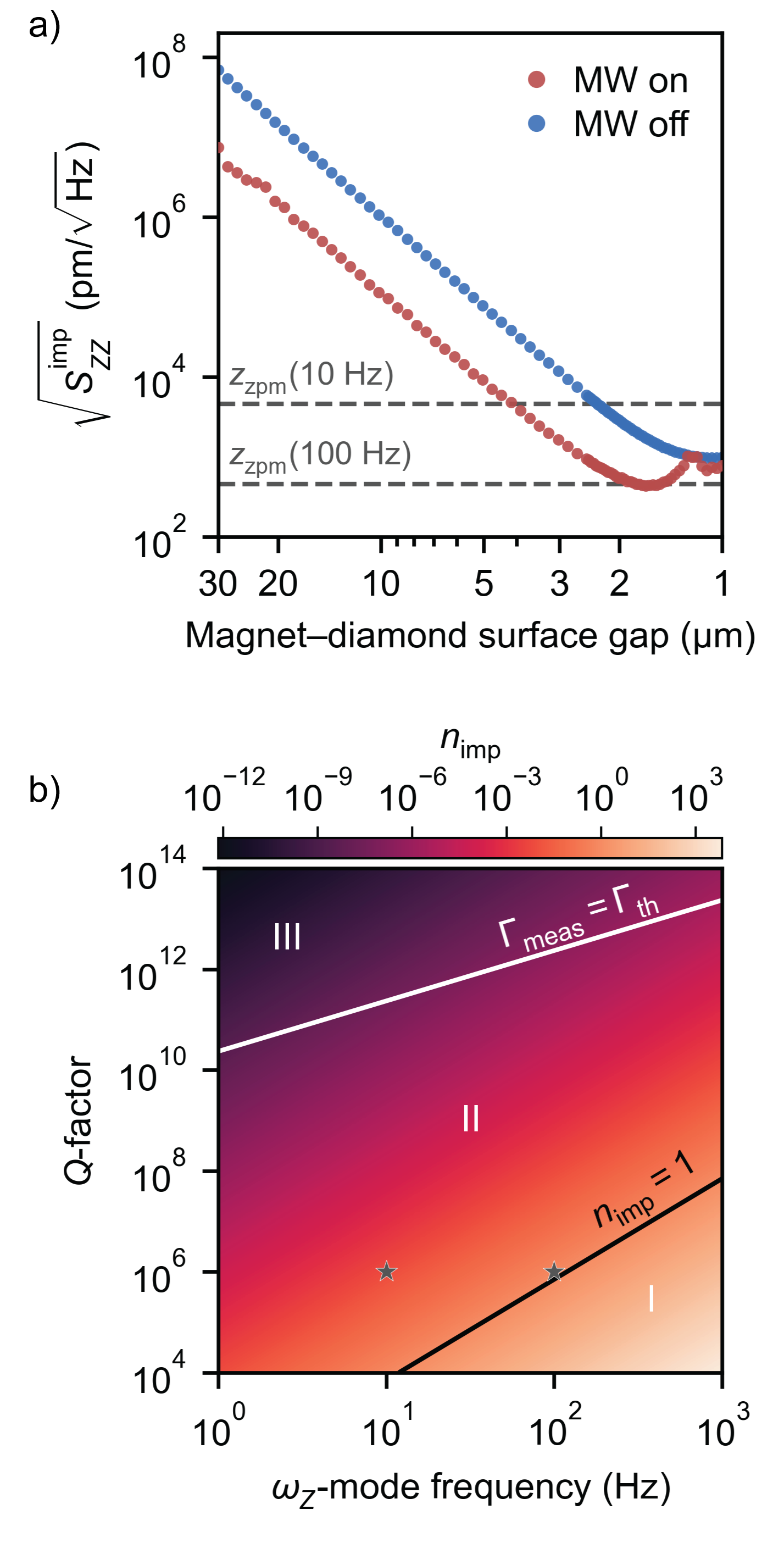}
\caption{\textbf{Limits of spin-mechanical displacement sensitivity for a $1~\mu$m-diameter magnet.} 
\textbf{a)} Simulated displacement-imprecision spectral density in the photon shot noise limit as a function of the distance along the $Z$-axis between the surfaces of a 1 $\mu$m-diameter spherical magnet, and the diamond bottom. The red curve shows detection with MW tone, with MW frequency chosen to maximize $|\partial I / \partial z|$ with $I$ the normalized fluorescence signal, and thus to maximize displacement sensitivity (see SI, Section I.J). The blue curve shows detection without MW tone, with a displacement-dependent signal arising from spin mixing. The gray dashed lines indicate the displacement-imprecision spectral density for which the RMS measurement noise, integrated over the mechanical linewidth, equals the zero-point motion for the indicated $\omega_Z$-mode frequencies at a fixed mechanical quality factor $Q = 10^6$. The center of the magnet and the NV center ensemble are located at $x=y=0$.
\textbf{b)} Heatmap of the measurement imprecision in terms of mechanical phonons $n_\text{imp}$ for MW-assisted detection as a function of the $\omega_Z$-mode frequency and quality factor. A surface gap of 1.675 $\mu$m is used, minimizing $\sqrt{S_\text{ZZ}^\text{imp}}$ in Panel (a). The solid black contour line indicates $n_\text{imp} = 1$. For $n_\text{imp} < 1$, the zero-point motion $z_\text{zpm}$ can be resolved through spin-based detection (region II), while for $n_\text{imp} > 1$ it cannot (region I). The solid white contour line indicates $\Gamma_\text{meas} = \Gamma_\text{th}$. For $\Gamma_\text{meas} > \Gamma_\text{th}$, the zero-point motion can be resolved at a rate faster than the thermal decoherence rate (region III), a necessary condition for active cooling to the motional ground state. The gray stars correspond to the $z_\text{zpm}$ reference lines in Panel (a).
}
\label{main-detection-sensitivity}
\end{figure}

For simplicity, we have kept all parameters of the magnetic Paul trap, as defined in~\cite{janse_characterization_2024}, at fixed values of $I_1$= 0.75 A$_\text{rms}$, $I_2$ = 1.45 A$_\text{rms}$ (current ratio of approximately 1.93), $f_\text{trap}$ = 181 Hz, $I_\text{top}$ = 0.230 A, and $I_\text{bottom}$ = 0.144 A. To identify the COM modes at these trap parameters, we use a weak (few nW) 633 nm HeNe laser that reflects light back from the magnet, while we analyze the modulated reflection as a function of time. The corresponding spectral density of the avalanche photodiode (APD) signal is shown in Fig. \ref{main-FFT-signal}a. In our setup, the mode along the $Y$-direction of the trap is best visible in reflection, while the mode along the axial $Z$-direction is barely visible. With the reflection spectrum as a reference, we probe the motion of the magnet by resonantly driving the ensemble of NV center spins with microwaves and by mechanically driving the magnet with a weak oscillating magnetic field to induce enough motion to make fluorescence oscillations appear. While sweeping the frequency of the weak mechanical drive, we measure the fluorescence time trace from the NV ensemble and calculate the spectral density amplitude at the driving tone frequencies to identify mode resonances (see Fig. \ref{main-FFT-signal}b). As expected, we observe that the response is strongest for MW frequencies with the largest fluorescence slope in the ODMR as a function of the MW frequency, shown in Fig \ref{main-FFT-signal}c. 

Interestingly, we can also observe oscillations in the fluorescence signal when no MW tone is applied. We ruled out that fluorescence was reflecting from the magnet by positioning the green laser far away from the magnet. We attribute the MW tone free oscillations of the fluorescence to spin mixing (see SI, Section I.I). Due to the structure of our diamond, we have off-axis magnetic field components $B_X, B_Y$, which couple to the $S_X, S_Y$ spin matrix operators, resulting in off-diagonal components in the Hamiltonian. As a result of this spin mixing, the steady-state populations are modified, such that the part of the brighter $m_s=0$ state population leaks into the darker $m_s= \pm1$ states. For example, when we excite the magnet by a short mechanical drive at resonance with the $\omega_Y$ mode (about 2 seconds), then measuring the mean fluorescence signal as we turn off the mechanical drive, reveals a ringdown curve in both cases where the MW tone is on and off (see Fig. \ref{main-FFT-signal}d). The amplitude of the fluorescence oscillations with no MW tone applied is around 0.15\%. When turning on the MW field, the amplitude increases to 0.4\% of the fluorescence signal.  

Having shown a proof of principle of spin-based readout of the mechanical motion of a levitated magnet with and without MW tone, we estimate whether this detection technique, upon miniaturization, is sensitive enough to resolve the zero-point motion along the $Z$-axis of a $1~\mu$m-diameter NdFeB spherical magnet, a size regime relevant to proposed mesoscopic quantum experiments~\cite{bose_spin_2017, streltsov_ground-state_2021}. For the spin ensemble, we will use a uniformly optically addressed 70 nm cubic spin ensemble with a high NV center concentration of 16 ppm and corresponding $T_2^{*} = 118$ ns~\cite{acosta_diamonds_2009}, and assume a photon rate per NV center of $5\cdot10^4$ counts/s~\cite{irber_robust_2021, han_dark_2012} (see SI, Section I.J for details). Assuming Poissonian photon shot noise, the displacement sensitivity is given by $\eta_Z = \sqrt{R}/|\partial R / \partial z|$ with $R$ the photon count rate on the detector, maximized at $5 \cdot 10^7$ counts/s~\cite{ceccarelli_recent_2021}. With the volume and density of this ensemble, we maximize the detector counts. In line with~\cite{aspelmeyer_cavity_2014, rossi_measurement-based_2018}, we express this sensitivity in terms of a symmetrized single-sided displacement-imprecision power spectral density $\bar{S}_{ZZ}^\text{imp} = 2\eta_Z^2$. The measurement imprecision in terms of mechanical phonons is then given by~\cite{rossi_measurement-based_2018}:
\begin{equation}
    n_\text{imp} = \frac{\bar{S}_{ZZ}^\text{imp}}{8z_\text{zpm}^2/\Gamma_Z},
\end{equation}
with $\Gamma_Z = \omega_Z/Q$ the mechanical linewidth, $Q$ the quality factor, and $z_\text{zpm} = (\hbar/(2 m \omega_Z))^{1/2}$ the zero-point motion for the $\omega_Z$ mode. For $n_\text{imp} < 1$, the displacement measurement is sufficiently sensitive to resolve motion at the zero-point scale $z_\text{zpm}$ within the mechanical linewidth $\Gamma_Z$.

Using the same numerical model as for Fig. \ref{main-odmr-linescan}b, we simulate $\bar{S}_{ZZ}^\text{imp}$ as a function of the distance between the surfaces of the diamond and magnet, both for detection with and without a MW tone, shown in Fig. \ref{main-detection-sensitivity}a. Displacement sensitivity without a MW tone improves substantially for smaller magnet-diamond separation due to increased magnetic field magnitude and thus spin mixing. However, we expect the sensitivity to reach an optimum for stronger fields, when the mixed spin eigenstates contain substantial contributions from both the $m_s=0$ and $m_s=\pm1$ bare states. Even stronger magnetic fields result in progressively smaller changes in the $m_s=0$ population of the eigenstates, reducing the fluorescence response (see SI, Section I.I). 

For detection with a MW tone, until a surface gap of approximately $1.5~\mu$m, the increasing magnetic field gradient of the particle improves the detection sensitivity here as well. However, for smaller gaps, the steepness of the ODMR slope starts to decrease due to inhomogeneous broadening, i.e. the distribution of transition frequencies is spread out over a wider spectral range, lowering the maximum fluorescence slope. As a result, the detection sensitivity worsens. Around a surface gap of $1.2~\mu$m, $|\partial f_-/\partial B|$ is minimal (see SI, Section I.H for details), suppressing the resonance-shift contribution. Consequently, the MW-assisted detection approaches the detection sensitivity without MW tone, consistent with spin mixing becoming the dominant detection mechanism. At even smaller gaps, $|\partial f_-/\partial B|$ starts increasing again, and the increasing magnetic field gradient can overcome the inhomogeneous broadening, improving the sensitivity despite the nonlinear Zeeman response.

Fig. \ref{main-detection-sensitivity}b shows $n_\text{imp}$ as a function of COM eigenfrequencies and quality factors for detection with MW tone. We predict that this detection scheme is sensitive enough to resolve the zero-point motion of mechanical resonators with eigenfrequencies ranging from 10 Hz (with $Q \sim 10^3-10^4)$ up to 1 kHz (with $Q \sim 10^7-10^8$).

For active cooling to the motional ground state, we additionally require that the detection rate $\Gamma_\text{meas} = z_\text{zpm}^2/(2\bar{S}_{ZZ}^\text{imp})$ exceeds the thermal decoherence rate $\Gamma_\text{th} = \Gamma_Z n_\text{th}$ with $n_\text{th}$ the thermal phonon population of the mechanical mode $\omega_Z$ at bath temperature $T_\text{bath}$. The condition $\Gamma_\text{meas} > \Gamma_\text{th}$ poses a more stringent requirement than $n_\text{imp} < 1$, as the former requires the zero-point motion to be resolved at a rate faster than the thermal decoherence rate. For a $\mathcal{O}(10~\text{Hz})$ mechanical resonator at $T_\text{bath} = 1$ mK, this requires $Q > 10^{11}$. Moreover, measurement back-action and feedback inefficiency needs to be taken into account for spin-based cooling to the ground state. Therefore, although this spin-based read-out scheme allows for zero-point motion resolved detection given the simulated sensitivity, active cooling to the ground state could still remain challenging. Alternative read-out schemes using coherent control of individual spins, rather than spin ensembles, could provide a route towards more efficient quantum measurements.\\

\section*{Discussion and outlook}
The optical addressability of a small subset of NV center spins is limited by the thickness of the diamond, resulting in a large gradient of couplings to the NV center spins. This could be resolved by using a diamond that has a thin doped layer with NV centers, preferably close to the magnet. Moreover, although we use a (100) cut diamond, resulting in equal couplings of the four populations to the COM modes, the large angle of the NV axes with the magnet field causes spin mixing, and, moreover, reduces the coupling strength. If, for instance, a (111) diamond would be used, one of the NV populations aligns with the magnetic field, maximizing the coupling to the field of the magnet. 

Apart from NV center spins, other spin systems have recently become available that present appealing features, such as molecular spins on a surface of hexagonal boron nitride~\cite{zheng_surface-scaffolded_2026}. Such spin systems ensure that all spins are located at exactly the same height, restricting the gradient of coupling to the magnet only to the plane. 

In this first proof of principle, we have measured a magnet of which the mass is too large for the spin-based forces to measurably affect the motion of the magnet. In recent work, we show that the magnetic Paul trap can be miniaturized to an on-chip version, in which a magnet of only 10 ng is stably levitated, reducing the mass by four orders of magnitude~\cite{janse_-chip_2026}. With further miniaturization and detection sensitivity optimization as discussed, we see a clear route towards resolving the zero-point motion of a levitated ferromagnet and spin-mechanical motion cooling.

\section*{Acknowledgments} 
We thank José Dupont for fruitful discussions regarding the master equation in the numerical model, and Michel Orrit and Martina Huber for providing access to optical and other lab equipment. This work was supported by the European Union (ERC StG, \mbox{CLOSEtoQG}, Project 101041115, \href{https://doi.org/10.3030/101041115}
{doi.org/10.3030/101041115}) and the Dutch Research Council (NWO SUMMIT.1.016, \href{https://doi.org/10.61686/EBSOG21615}{doi.org/10.61686/EBSOG21615}; NWO VI.Vidi.243.204, \href{https://doi.org/10.61686/YIFLO75376}{doi.org/10.61686/YIFLO75376}; NWO NGF.1623.23.032, \href{https://doi.org/10.61686/ONQOV87448}{doi.org/10.61686/ONQOV87448}). M.L.M. wishes to thank the Swiss National Science Foundation for support (SNSF, Postdoc.Mobility Fellowship, grant nr. P500-2 235435 / 1).

\section*{Data availability}
The data that support the findings of this study are available from the corresponding author upon reasonable request. 

\section*{Competing interests} 
The authors declare no competing interests. 

\section*{Additional information}
Correspondence and requests for materials should be addressed to Bas Hensen.

\onecolumngrid

\bibliography{references}

\end{document}

\title{Supplementary Information: Spin-based readout of the mechanical motion of a levitated ferromagnet}

\author{Robert Smit\,\orcidlink{0000-0003-2576-4851}}
\thanks{These authors contributed equally to this work and share first authorship.}

\author{Martijn Janse\,\orcidlink{0000-0002-3877-9019}}
\thanks{These authors contributed equally to this work and share first authorship.}

\author{Eli van der Bent\,\orcidlink{0009-0001-4270-8221}}
\author{Richard Wagner\,\orcidlink{0009-0009-8251-4462}}
\author{M. Luisa Mattana\,\orcidlink{0009-0003-1793-0378}}
\author{Bálint Bosman\,\orcidlink{0009-0006-6913-8739}}

\author{Bas Hensen\,\orcidlink{0000-0003-1754-6029}}
\email{hensen@physics.leidenuniv.nl}
\address{Leiden Institute of Physics, Leiden University, P.O. Box 9504, 2300 RA Leiden, The Netherlands}

\date{\today}

\maketitle

\section{Numerical model of spin ensemble response to magnetic field}

\subsection{Magnetic field and the static Hamiltonian}
\begin{figure*}[h]
\centering
\includegraphics[]{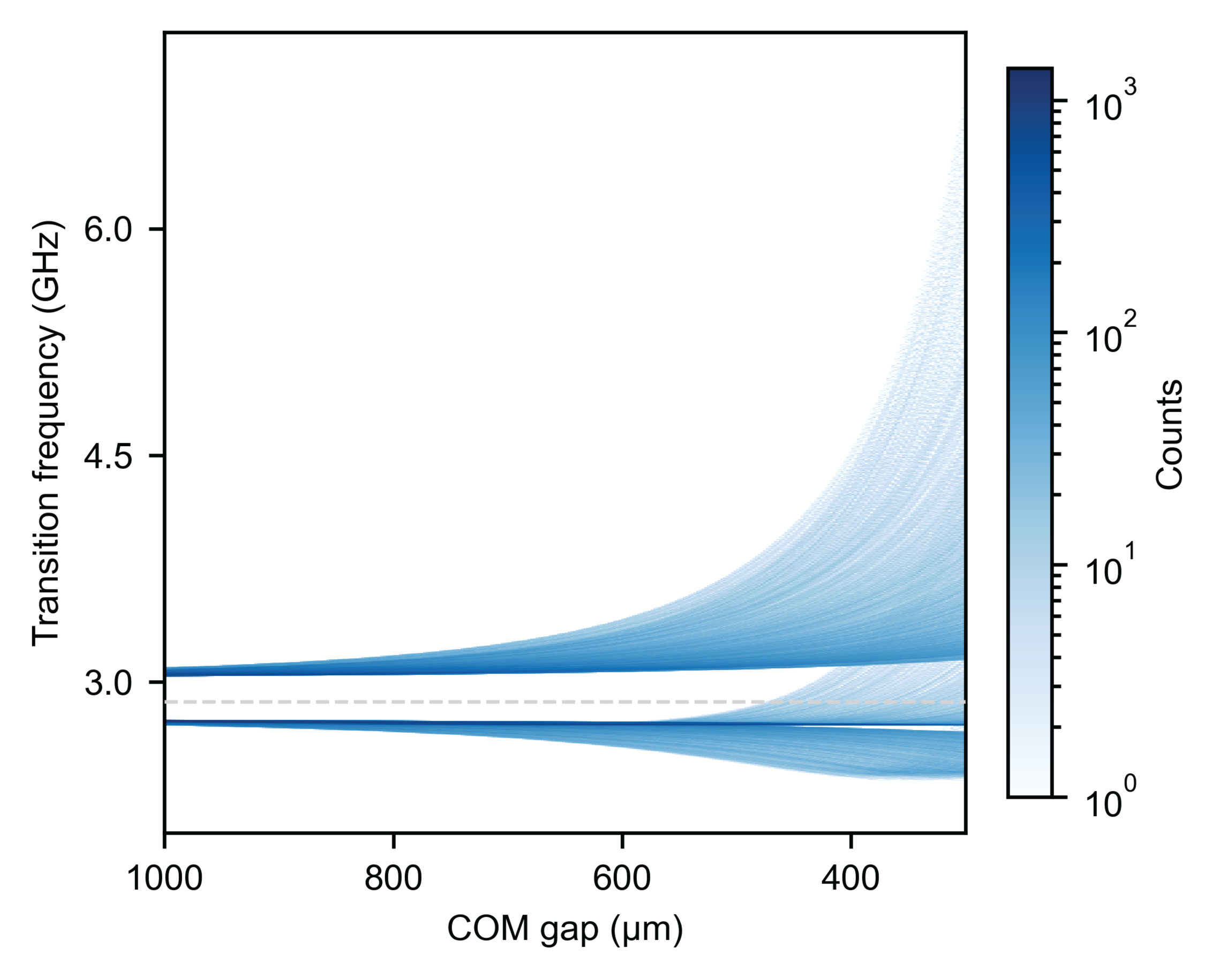}
\caption{\textbf{Dependence of transition frequencies on spin-magnet distance.} Simulation of $\ket{0} \leftrightarrow \ket{+1}$ and $\ket{0} \leftrightarrow \ket{-1}$ transition frequencies for an NV spin ensemble subject to an external field $B_0 = 8$ mT and the field of a static levitating 250 $\mu$m cubic magnet. Here, the beam waist $w_0 \approx 5.6~\mu$m, and the Rayleigh length $z_R \approx455~\mu$m from the experiment are used. The center of mass (COM) of the magnet is positioned at $x = 100~\mu$m and $y = 0~\mu$m, and the gap between the magnet COM and the diamond bottom surface (COM gap) is varied by displacement along the $Z$-axis. The $B_0$-field results in a finite splitting even at large COM gap. The gray dashed line indicates the zero-field splitting $D = 2.87$ GHz. Although four distinct transition branches are expected from symmetry at $x = 100~\mu$m and $y = 0~\mu$m, the transitions overlap to form two broadened bands even at a COM gap of 1000 $\mu$m. As the magnet approaches the diamond, the increasing field inhomogeneity across the large focal volume causes additional broadening and overlap of the distributions of the transition frequencies. For small COM gap, the magnetic field becomes sufficiently strong to produce appreciable non-linear Zeeman corrections to the transition frequencies.}
\label{sm-transition-freqs}
\end{figure*}

\begin{figure*}[h]
\centering
\includegraphics[width=0.7\textwidth]{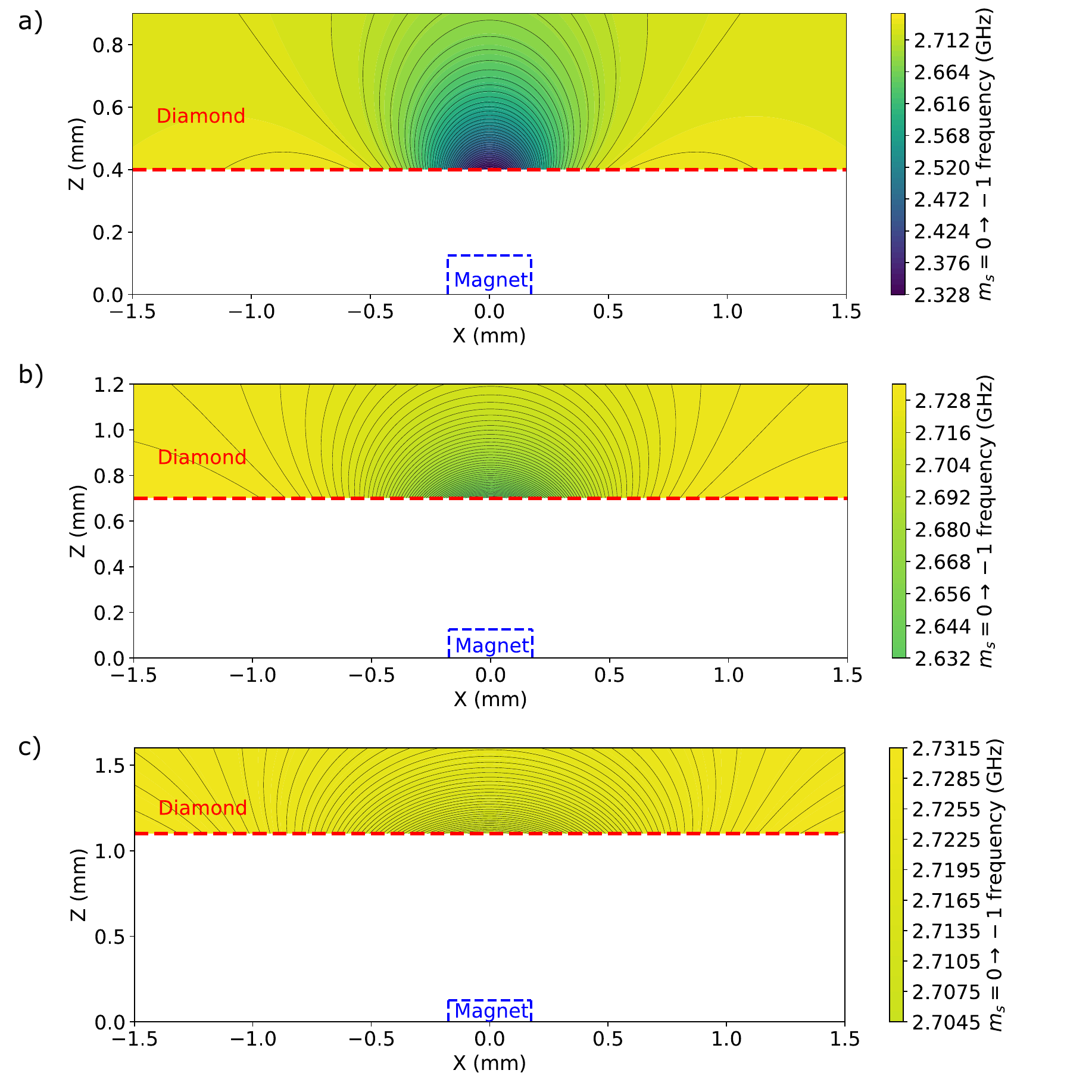}
\caption{\textbf{Spatial variation of the $f_-$ transition frequency.} The magnetic field of the levitating magnet shifts the transition frequency $f_-$ according to Eqn. \ref{trans-freq-2nd-order}. The spatial variation of this shift is shown in the $XZ$-plane. The magnet is indicated in blue, whereas the bottom surface of the diamond is indicated in red. The contours shows lines of equal transition frequency. The distance between the center of mass of the magnet and the bottom of the diamond surface is \textbf{a)} $400~\mu$m, \textbf{b)} $700~\mu$m, and \textbf{c)} $1.1$ mm.}
\label{sm-trans-freq-xz-plane}
\end{figure*}

In order to understand the response of an ensemble of NV center electron spins to the total magnetic field in the experiment, in particular the field of the levitating ferromagnet, we have numerically modeled the system. The total field in the laboratory frame $\vec{B}$ at an NV center position $\vec{r}$ is given by:
\begin{align}
    \vec{B}(\vec{r}, z_m) &= \vec{B}_0 + \vec{B}_1 + \vec{B}_m\\
    &= B_0\hat{Z} + B_m(\vec{r} - z_m\hat{Z})
\end{align}
with $z_m$ the $Z$-position of the magnet centered at $x=y=0$, $\vec{B}_0$ the static field aligning the ferromagnet, $\vec{B}_1$ the trap field, and $\vec{B}_m$ the field of the levitating ferromagnet. We assume that $\vec{B}_1$ is negligible in comparison to $\vec{B_0}$ and $\vec{B}_m$. This is a valid assumption, as $B_1 \approx 0.5$ mT (see Section \ref{sm-sec-setup-characterization}), whereas $B_0 \approx 8$ mT (see Section \ref{sm-sec-B0-fit}) and $B_m$ can range from a couple of mT up to more than 100 mT. We calculate $\vec{B}_m$ for a uniformly magnetized NdFeB magnet with remanent field $B_r = 1.4$ T (unless mentioned otherwise) and a mass density $\rho = 7.5 \cdot 10^3$ kg/m$^3$, using the Python package Magpylib~\cite{ortner_magpylib_2020}, either for a $250~\mu$m cubic magnet (see Fig. 2 in the main text) or a $1~\mu$m-diameter spherical magnet (see Fig. 4 in the main text). We project the laboratory magnetic field along the four crystallographic NV orientations $\hat{n}_i$ for the (100) cut diamond, which constitute their own frames of reference as opposed to the lab frame defined in Fig. 1 in the main text. The orientations are given by the following unit vectors: 
\begin{equation}
\hat{n}_i = \frac{1}{\sqrt{3}}
\left\{
\begin{array}{l}
(+1,+1,+1) \\
(+1,-1,-1) \\
(-1,+1,-1) \\
(-1,-1,+1)
\end{array}
\right.
\end{equation}
To transform the lab frame ($X$-, $Y$-, and $Z$-axis) to the reference frames of the four NV populations, we define a rotation matrix $R_i$. Principally, this transforms the field into a frame in which there is a component parallel to the NV axis ($Z'$-axis) and two orthogonal components ($X'$- and $Y'$-axes). We can then calculate the ground-state spin-1 Hamiltonian in the new frame:
\begin{align}
\frac{H_i}{\hbar} &= DS_{Z'}^2 + \gamma_e (R_i \vec{B}) \cdot \vec{S}',\\
&= DS_{Z'}^2 + \gamma_e (B_{X'} S_{X'} + B_{Y'} S_{Y'} + B_{Z'} S_{Z'}),
\label{SM-hamiltonian}
\end{align}
with the spin operator $\vec{S}'$ defined in the local NV frame, the zero-field splitting $D = 2.87$ GHz, and gyromagnetic ratio for the electron $\gamma_e = 28$ GHz/T. Per NV orientation $\hat{n}_i$, we take $\hat{e}_{Z'} = \hat{n}_i$ to form an orthonormal basis $\{\hat{e}_{X'},\hat{e}_{Y'},\hat{e}_{Z'}\}$ with corresponding projected magnetic fields $\{B_{X'}, B_{Y'}, B_{Z'}\}$ in the NV frame. The model randomly samples $N$ spin positions $\vec{r}$ and crystallographic orientations $\hat{n}_i$, and for each spin diagonalizes the Hamiltonian in Eqn. \ref{SM-hamiltonian}. The resulting three eigenstates $\ket{\psi_0}, \ket{\psi_\pm}$ (with energy eigenvalue $E_0, E_\pm$, respectively) are labeled according to their overlap with the bare states $\ket{0}, \ket{\pm1}$, which remains well-defined even for substantial transverse magnetic fields and thus spin mixing. Although the numerical simulation uses the exact diagonalization of the Hamiltonian, we show the transition frequencies $f_\pm$ up to second-order perturbation correction for reference:
\begin{align}
    &f_+ = \frac{|E_+ - E_0|}{h} = D + \gamma_e B_{||} + \frac{\gamma_e^2B_\perp^2}{2}\bigg( \frac{2}{D+\gamma_e B_{||}} + \frac{1}{D-\gamma_e B_{||}} \bigg)\\
    &f_- = \frac{|E_- - E_0|}{h} = D - \gamma_e B_{||} + \frac{\gamma_e^2B_\perp^2}{2}\bigg( \frac{1}{D+\gamma_e B_{||}} + \frac{2}{D-\gamma_e B_{||}} \bigg)
    \label{trans-freq-2nd-order}
\end{align}
where we use the parallel field $B_{||} = B_{Z'} = \vec{B}\cdot\hat{n}_i$, and the perpendicular field $B_\perp = (B_{X'}^2 + B_{Y'}^2)^{1/2}$. In general, the ODMR signal shows eight resonances (four NV orientations with two transitions $f_\pm$). However, along the symmetry $XZ$-plane of the ferromagnet, the four orientations form two equivalent pairs and thus four resonances. Along the $Z$-axis (for $x=y=0$), this is further reduced to two resonances, one for $f_+$ and one for $f_-$. Moreover, the model samples according to the spatial intensity distribution of a propagating Gaussian laser beam, characterized by its beam waist $w_0$ (in the $X$- and $Y$-direction) and its Rayleight length $z_R$ (in the $Z$-direction). A larger spatial extent of the optically sampled spin ensemble (due to larger values of $w_0$ or $z_R$), or a stronger magnetic field gradient resulting from a reduced spin–magnet distance, leads to increased inhomogeneous broadening of the transitions, as shown in Figs.~\ref{sm-transition-freqs} and \ref{sm-trans-freq-xz-plane}.

\subsection{MW tone and rotating-wave approximation}
For the Hamiltonian of a spin subject to a MW tone, we use the eigenbasis of the static Hamiltonian $\ket{\psi_0}, \ket{\psi_\pm}$, instead of the bare eigenstates $\ket{0}, \ket{\pm1}$, to take into account spin mixing~\cite{kolbl_determination_2019, childress_bias-field-free_2025}. This is necessary because for large $B_\perp$, the bare eigenstates cease to be accurate eigenstates. Using the rotating-wave approximation, we write the Hamiltonian with MW tone as:
\begin{equation}
    \frac{H_\text{RWA}}{\hbar} = -\Delta_+\ket{\psi_+}\bra{\psi_+} -\Delta_-\ket{\psi_-}\bra{\psi_-} + \frac{\Omega_+}{2}\bigg( \ket{\psi_+}\bra{\psi_0} + \ket{\psi_0}\bra{\psi_+} \bigg) + \frac{\Omega_-}{2}\bigg( \ket{\psi_-}\bra{\psi_0} + \ket{\psi_0}\bra{\psi_-} \bigg)  
\end{equation}
with detuning $\Delta_\pm = f_\text{MW} - f_\pm$ and angular Rabi frequencies $\Omega_\pm$. We do not include the $\ket{\psi_+} \leftrightarrow \ket{\psi_-}$ transition in the Hamiltonian, since it is forbidden by selection rules for no transverse field, and we assume it is off resonant also for non-zero transverse field. A bare-state angular Rabi frequency $\Omega_\pm^\text{ref}$ (corresponding to a homogeneous MW tone) is specified as reference for all spins. For each spin, the effective angular Rabi frequency is calculated in the local eigenbasis:
\begin{equation}
    \Omega_\pm = \Omega_\pm^\text{ref} \frac{|\bra{\psi_\pm}S_{X'} \ket{\psi_0}|}{|\bra{\pm1}S_{X'} \ket{0}|}
\end{equation}
where we take the $S_{X'}$ spin operator along the $X'$-axis. For the 250 $\mu$m cubic magnet simulation we use $\Omega_\pm/2\pi = 1$ MHz, whereas for the 1 $\mu$m spherical magnet we use $\Omega_\pm/2\pi = 10$ MHz. Since $f_\pm \gg \Omega_\pm/2\pi$, it is valid to take the rotating-wave approximation.

\subsection{Solving the master equation}\label{sm-solving-master-eqn}
For every sampled spin, we calculate its steady-state density matrix $\rho_j^{ss}$ with Python package QuTiP~\cite{johansson_qutip_2012} by solving the Lindblad master equation for the steady state $d\rho_j/dt = 0$:
\begin{equation}
    \frac{d\rho_j}{dt} = -\frac{i}{\hbar} \big[ H_\text{RWA,j}, \rho_j \big] + \sum_k \mathcal{D}[L_k]\rho_j = 0,
\end{equation}
with the Lindblad dissipator $\mathcal{D}$ given by:
\begin{equation}
    \mathcal{D}[L_k]\rho_j = L_k\rho_j L_k^\dagger - \frac{1}{2}\{L_k^\dagger L_k, \rho_j \}
\end{equation}
where $L_k$ are the Lindblad operators. The sum over k contains all the decoherence mechanisms: relaxation between $\ket{0}$ and $\ket{\pm 1}$ at rate $\gamma_1 = 1/T_1$, dephasing at rate $\gamma_\phi \approx 1/T_2^*$, and green laser spin polarization at rate $\gamma_\text{laser}$:
\begin{align}
    &L_{\pm0} = \sqrt{\gamma_1}\ket{0}\bra{\pm 1}, &&\text{(Relaxation)}\\
    &L_{0\pm} = \sqrt{\gamma_1}\ket{\pm 1}\bra{0}, &&\text{(Relaxation)}\\
    &L_{\pm\pm} = \sqrt{\gamma_\phi}\ket{\pm 1}\bra{\pm 1}, &&\text{(Dephasing)}\\
    &L_{00} = \sqrt{\gamma_\phi}\ket{0}\bra{0}, &&\text{(Dephasing)}\\
    &L_{\text{laser},\pm} = \sqrt{\gamma_\text{laser}}\ket{0}\bra{\pm 1}. &&\text{(Green-laser polarization)}
\end{align}
The Lindblad operators are defined in the bare spin basis and transformed to the eigenbasis of the static Hamiltonian before solving the master equation. We note that the phenomenological optical pumping $L_{\text{laser},\pm}$ preferentially populates the $\ket{0}$ state. The branching ratios of the field-dependent singlet decay to the ground-state eigenstates are neglected, which is an approximation for weak spin mixing.\\

We use $T_1 = 1~$s and $T_2^* = 1 ~\mu$s (DNVB-1, Element Six), and $\gamma_\text{laser} = 1$ MHz as a phenomenological parameter. In this way, we create an effective channel that accounts for green-laser spin polarization to the ground state and spin-dependent fluorescence, without having to introduce excited or intersystem-crossing energy levels. Once we have obtained $\rho_j^\text{ss}$, we calculate the normalized fluorescence $I_j$ per spin from the expectation value of the bare $\ket{0}$ population $p_{0,j}$ by introducing phenomenological parameters for ODMR intensity $I_0$ (for a normalized fluorescence signal, $I_0 = 1)$ and the $\ket{0}$-state-population-to-fluorescence conversion factor $\beta_\text{fl}$:
\begin{equation}
    I_j = I_0[1-\beta_\text{fl}(1-p_{0,j})],
\end{equation}
with $p_{0,j} = \text{Tr}(P_0\rho_j^\text{ss})$ where $P_0$ is the projector on the $\ket{0}$ state. We note that $\beta_\text{fl}$ is not necessarily equal to the contrast of the ODMR resonance for the normalized signal. It is an effective parameter because we use a simplified ground-state model with only three energy levels, omitting the excited and intersystem-crossing levels, with a phenomenological pump rate. The parameter $\beta_\text{fl}$ is required as an optical conversion factor between the $\ket{0}$-state population $p_{0,j}$ and the signal $I_j$, and in practice also depends on the optical collection efficiency. We estimate the value for $\beta_\text{fl}$ from the experimental data of the 250 $\mu$m levitating cubic ferromagnet by comparing the ensemble ODMR resonance depth $\Delta I$ to $\beta_\text{fl} \Delta p_0$. Possible deviations of $p_0$ from reality due to the phenomenological model are absorbed into $\beta_\text{fl}$, such that the model matches $\Delta I$ of the experimental data. We assume $\beta_\text{fl}$ to be similar for the 1 $\mu$m sphere simulation because the magnet influences the value of $p_0$ and not the optical conversion $\beta_\text{fl}$ per se. We verify that with this fitted value of $\beta_\text{fl}$, the simulated ODMR resonance depth $\Delta I$ never drops below approximately $85\%$ for a given Rabi frequency, to guarantee a realistic comparison to an ODMR experiment.\\

Finally, we obtain the ensemble fluorescence signal by averaging the fluorescence $I_j$ over all $N$ spins randomly sampled according to the spatial intensity distribution of the excitation laser (see Subsection \ref{section_focal_volume}):
\begin{equation}
    I=\frac{1}{N}\sum_{j=1}^{N} I_j(\vec{r}_j).    
\end{equation}

\subsection{Determining the external magnetic field $B_0$}\label{sm-sec-B0-fit}
\begin{figure*}[!h]
\centering
\includegraphics[]{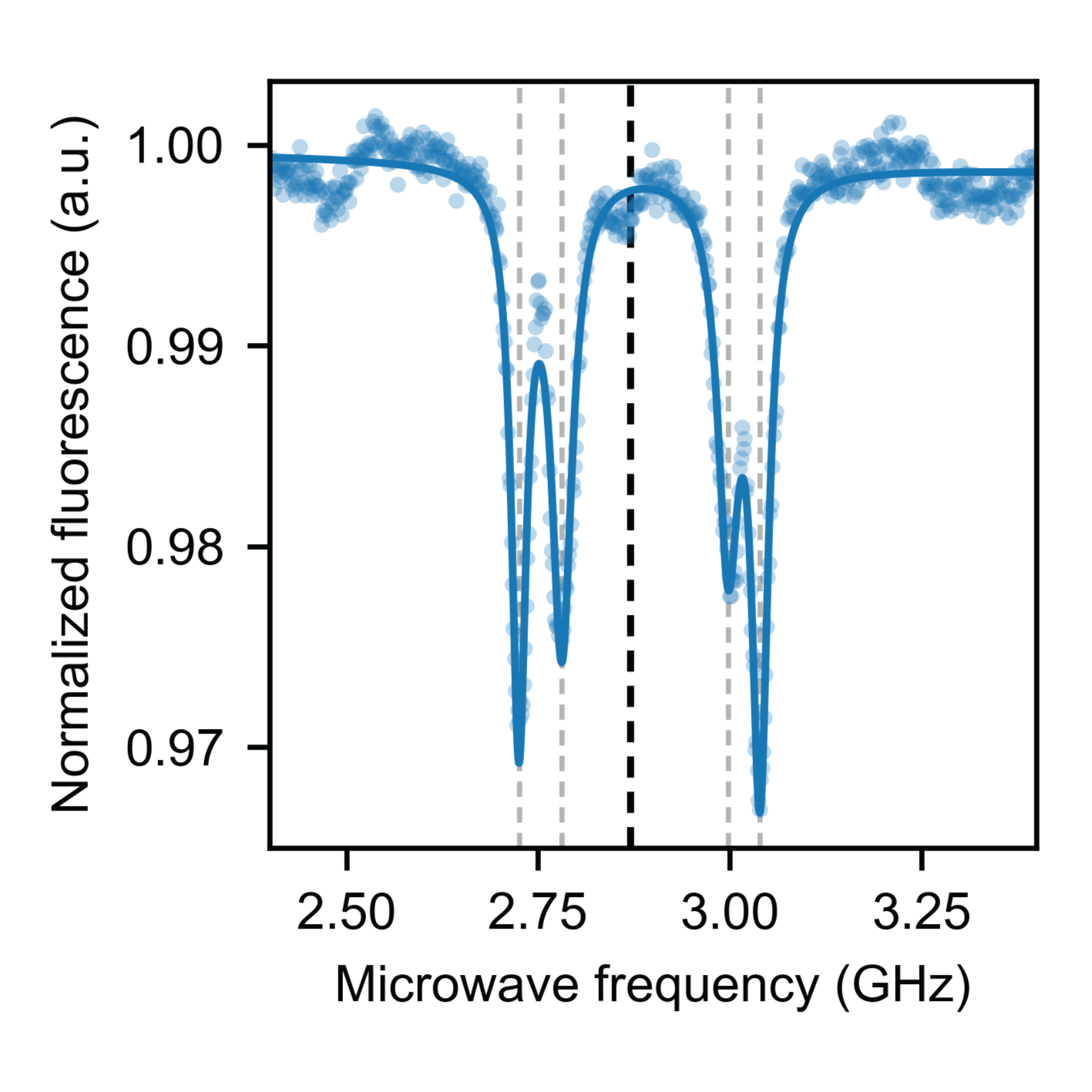}
\caption{\textbf{$B_0$-field fit from NV center magnetometry.} Lorentzian fit to normalized ODMR experimental data points for a levitated 250 $\mu$m cubic magnet with COM at $\vec{r} = (-850, 0, -700)~\mu$m below the diamond bottom surface. The total magnetic field in the lab frame is reconstructed from the fitted transition frequencies (indicated by the grey dashed lines) by using the known projections of the magnet field along the NV axis orientations in the (100) cut diamond. We correct for the contribution of the levitated magnet to estimate the $B_0$-field magnitude. The zero-field splitting $D = 2.87$ GHz is indicated by the black dashed line.}
\label{sm-B0-fit}
\end{figure*}

We determine the value for the external magnetic field $B_0$ from fitting a four-Lorentzian lineshape to the experimental ODMR data at $\vec{r} = (-850, 0, -700)~\mu$m, where the origin is at the diamond bottom surface along the $Z$-axis through the center of mass of the magnet. We estimate the resonance frequencies $f_1 < f_2 < D < f_3 < f_4$, shown in Fig. \ref{sm-B0-fit}. Using the first-order Zeeman shift:
\begin{align}
    &|B_{||,1}| = \frac{f_3-f_2}{2\gamma_e},\\
    &|B_{||,2}| = \frac{f_4-f_1}{2\gamma_e},
\end{align}
Using $B_{||,i} = \vec{B}\cdot\hat{n}_i$, $\hat{n}_1 = (1,1,1)/\sqrt{3}$, and $\hat{n}_2 = (1,-1,-1)/\sqrt{3}$, we can reconstruct the total magnetic field $\vec{B} = (B_X, B_Y, B_Z)$ in the laboratory frame:
\begin{align}
    &B_X = \frac{\sqrt{3}}{2}(|B_{||,1}| + |B_{||,2}|),\\
    &B_Z = \frac{\sqrt{3}}{2}(|B_{||,1}| - |B_{||,2}|).
\end{align}
Moreover, in the $XZ$-plane, we assume $B_Y = 0$. Since the $B_0$-field is aligned along the $Z$-axis, we finally estimate $B_0 = 8$ mT by subtracting the $Z$-component of the levitating magnet field in the laboratory frame from the total magnetic field along the $Z$-axis $B_Z$.

\begin{figure*}[t!]
\centering
\includegraphics[]{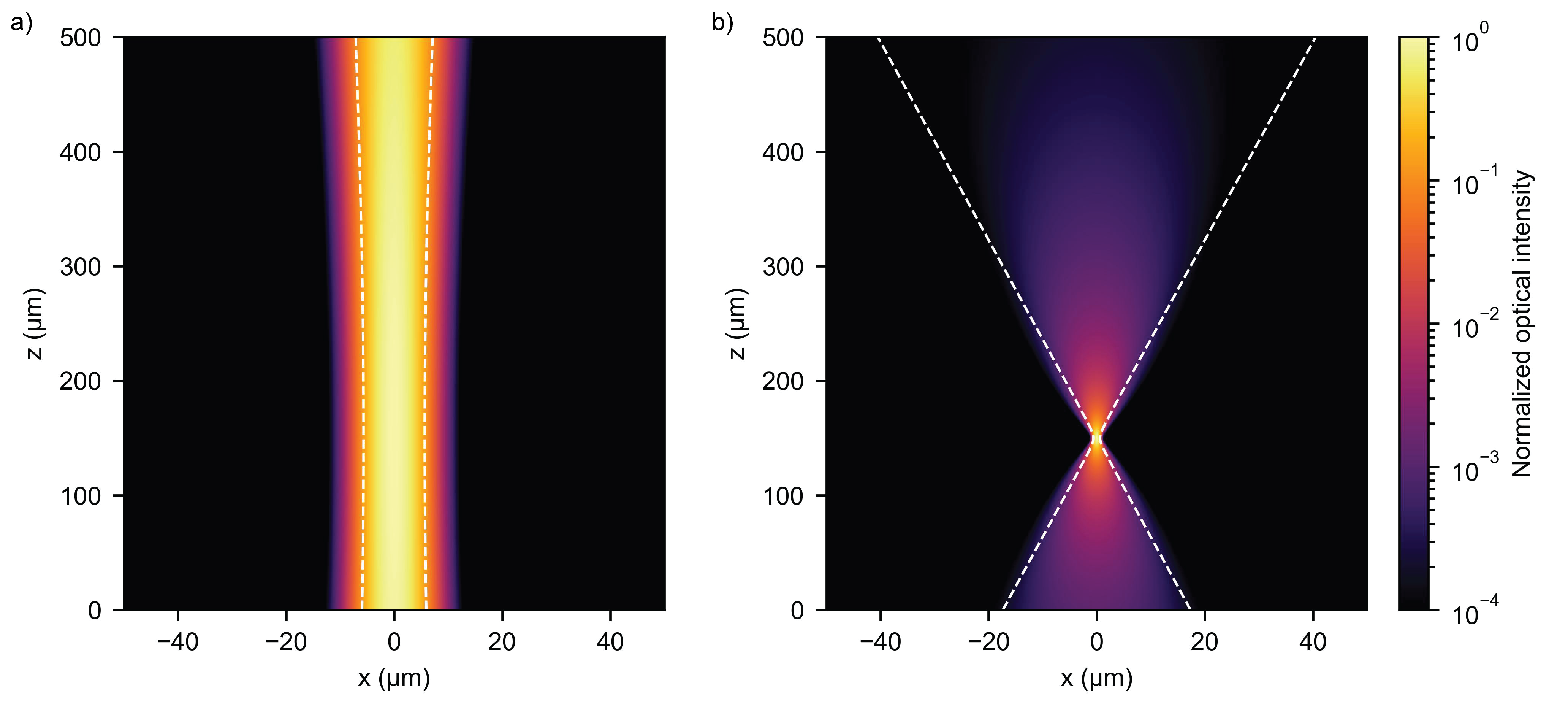}
\caption{\textbf{Calculated spatial intensity profile of a propagating Gaussian beam.} Spatial intensity profile of a Gaussian laser beam inside the diamond. The calculation assumes a wavelength of $\lambda=532$ nm, a refractive index of diamond $n=2.42$, ideal Gaussian-beam propagation ($M^2=1$) and a Mitutoyo M Plan Apo 10× objective (NA = 0.28) objective. We estimate the beam focus to be positioned at $z=150~\mu$m within the 500 $\mu$m thick diamond, with $z=0~\mu$m the bottom of the diamond. The color scale indicates the optical intensity normalized to its maximum in each panel. The white dashed lines indicate the $1/e^2$ beam radius $w(z)$. \textbf{a)} Simulated beam intensity profile inside the diamond for an incident beam diameter of 1.2 mm at the back aperture of the objective, as used in the experiment. We note that the objective was substantially underfilled. This yields a beam waist of $w_0=5.6~\mu$m and a Rayleigh length of $z_R=455~\mu$m. \textbf{b)} For an incident beam diameter of 11.2 mm, i.e. a completely filled objective, we obtain $w_0=0.60~\mu$m and $z_R=5.2~\mu$m. This configuration is shown as a comparison and was not used in the experiment.}
\label{sm-gaussian-beam-intensity-distribtution}
\end{figure*}

\subsection{Spatial intensity profile of a propagating Gaussian beam}\label{section_focal_volume}
The spatial sampling probability $\mathcal{P}(\vec{r})$ of the simulated NV center spins is proportional to the intensity profile of a propagating Gaussian beam:
\begin{equation}
    \mathcal{P}(\vec{r})\propto\left(\frac{w_0}{w(z)}\right)^2
\exp\left(-\frac{2(x-x_0)^2+2(y-y_0)^2}{w(z)^2}\right),    
\end{equation}
where $(x_0,y_0)$ denotes the transverse position of the beam axis. The beam radius $w(z)$ is then given by:
\begin{equation}
    w(z)=w_0\sqrt{1+\left(\frac{z-z_0}{z_R}\right)^2},    
\end{equation}
where $w_0$ is the beam waist at the focal plane $z=z_0$ and $z_R$ is the Rayleigh length inside the diamond. We assume ideal propagation of a Gaussian beam in the paraxial approximation, such that we can estimate the parameters via:
\begin{equation}
    w_0=\frac{M^2\lambda}{\pi\mathrm{NA}_{\mathrm{eff}}},
    \qquad
    z_R=\frac{\pi n w_0^2}{M^2\lambda},    
\end{equation}
where $\lambda$ is the laser (vacuum) wavelength, $n$ is the refractive index of diamond, and $M^2$ is the beam-quality factor, which we assume to be $M^2 = 1$. For an underfilled objective pupil, we estimate the effective numerical aperture as:
\begin{equation}
    \mathrm{NA}_{\mathrm{eff}}\approx\frac{D_{\mathrm{beam}}}{2f},    
\end{equation}
with $D_{\mathrm{beam}}$ the incident $1/e^2$ intensity diameter and $f$ the focal length of the objective. Our experimental parameters are $\lambda = 532$ nm, $n = 2.42$ (diamond), and we used a beam profiler to measure $D_{\mathrm{beam}} = 1.2$ mm. We obtain $\mathrm{NA}_{\mathrm{eff}}\approx0.03$, yielding $w_0\approx5.6~\mu$m and $z_R\approx455~\mu$m. The resulting optical intensity distribution for this substantially underfilled objective is shown in Fig.~\ref{sm-gaussian-beam-intensity-distribtution}, alongside with the distribution we would have obtained for a fully filled objective.\\

As Fig.~\ref{sm-gaussian-beam-intensity-distribtution} shows, the underfilling of the objective leads to an increased beam waist. However, the effect of the extended beam waist (and thus of the underfilling) on the simulated ODMR response is relatively small. The magnetic field varies only weakly in the transverse or lateral direction for a beam waist increased from approximately 0.6 to 5.6 $\mu$m, leading to little additional inhomogeneous broadening. The dominant contribution to the broadening comes from the magnetic field variation in the axial direction (along the $Z$-axis). In the model, spins are sampled according to the intensity distribution of the propagating Gaussian beam and thus sampled throughout the diamond thickness, either when underfilled or completely filled. After all, the Gaussian-beam intensity integrated over the lateral plane is independent of the axial position. Only the beam radius $w(z)$ varies with axial position, changing the sampling width in the lateral plane.

\subsection{Determining the distance between the levitated ferromagnet and the diamond}
As mentioned in the main text, the diamond is separated from the levitated ferromagnet using a $400~\mu$m spacer placed on top of the printed circuit board. Moreover, the spacer is placed on top of the trap tracks, which have a finite height of $35~\mu$m. Nevertheless, the distance $d$ between the center of mass of the magnet and the diamond bottom surface is not exactly known. To better estimate the magnet-diamond distance, we have simulated three different combinations of the magnet remanent field $B_r$ and the distance $d$.\\

\begin{figure*}[!htbp]
\centering
\includegraphics[]{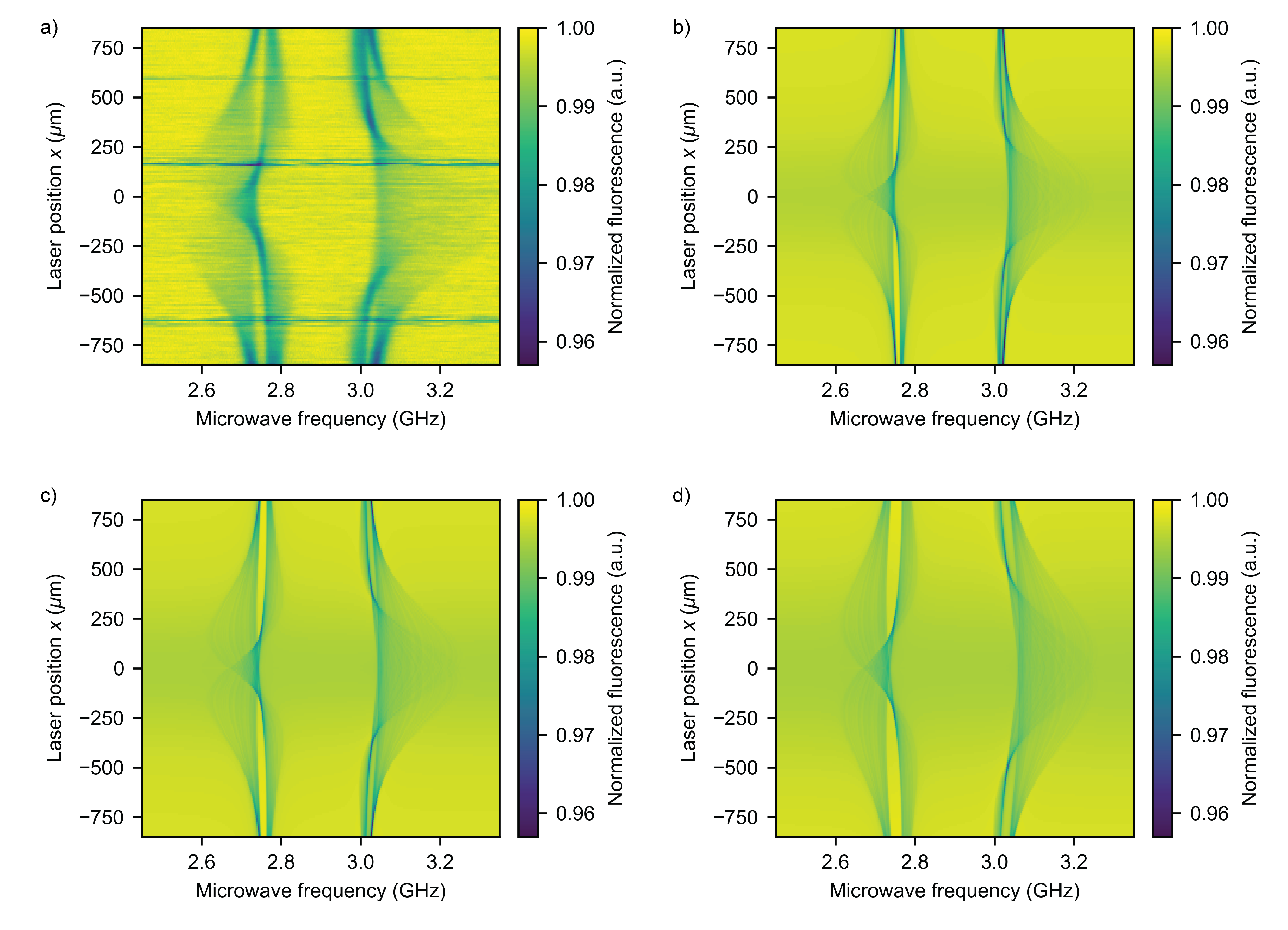}
\caption{\textbf{Position-dependent ODMR signal for different values of $B_r$ and $d$.} \textbf{a)} Experimental data for measured fluorescence as a function of the microwave frequency and the position of the laser focal spot on the diamond along the $X$-axis. To determine for which values for remanent field $B_r$ and distance $d$ the simulated fluorescence signal best reproduces the experimental data in Panel (a), we have performed three simulations: \textbf{b)} $B_r = 1.4\cdot(400/700)^3 \approx 0.26$ T and $d = 400~\mu$m, \textbf{c)} $B_r = 1.4\cdot(500/700)^3 \approx 0.51$ T and $d = 500~\mu$m, and \textbf{d)} $B_r = 1.4$ T and $d=700~\mu$m.
}
\label{sm-distance-magnet-diamond}
\end{figure*}

The three simulations are shown in Fig.~\ref{sm-distance-magnet-diamond}b-d and use a constant ratio of $B_r/d^3$ for which the transition frequencies in the experimental data in Panel (a) are approximately reproduced. Panel (b) used $B_r = 1.4\cdot(400/700)^3 \approx 0.26$ T and $d = 400~\mu$m. Panel (c) uses $B_r = 1.4\cdot(500/700)^3 \approx 0.51$ T and $d = 500~\mu$m. Panel (d) uses $B_r = 1.4$ T and $d=700~\mu$m. Although the magnetic field magnitude $B_r/d^3$ is kept constant, the spectral broadening of the transition frequencies changes between the Panels. By comparing the spectral broadening of the experimental and simulation data, we find that Panel (c) and (d) best reproduce the measurements in Panel (a).\\

%discuss sims and Br, d combinations
%Br: using Br 1.4T vs 1.4/(500/700)^3 vs 1.4/(400/700)^3
%discuss Br/d3 and Br/d4!

To more precisely estimate the distance $d$, we also need to consider the levitation height of the ferromagnet relative to the trap center. This height is set by a balance of the gravitational force, pulling the magnet away from the diamond ($-Z$-direction), and the magnetic field gradient $\partial B_0/\partial z$ induced by the external $B_0$-field, pulling the magnet towards the diamond ($+Z$-direction). We obtain:
\begin{equation}
    m\omega_Z^2 (d-d_0) = mg - \mu_Z \frac{\partial B_0}{\partial z}
    \label{sm-lev-height-eqn}
\end{equation}
with $m = \rho V = \rho L^3$ the mass, $\rho = 7.5\cdot10^3$ kg/m$^3$ the mass density, $V$ the volume, and $L = 250~\mu$m the side length of the cubic magnet. $\omega_Z/2\pi \approx 30$ Hz is the eigenfrequency of the $\omega_Z$ mode, $d_0 = 435~\mu$m the distance between the trap center and the diamond bottom surface, $g$ the gravitational acceleration, and $\mu_Z = B_rV/\mu_0$ the magnetic dipole moment of the magnet, and $\mu_0$ the magnetic permeability of free space. Using the external coil currents mentioned in the main text, $I_\text{top}$ = 0.230 A and $I_\text{bottom}$ = 0.144 A, we estimate $\partial B_0/\partial z \approx 0.195$ T/m from the finite-element simulations of the same coils in~\cite{janse_characterization_2024}.\\

We will now compare the levitation heights from Eqn.~\ref{sm-lev-height-eqn} using the simulation values of $B_r$ and $d$ (with constant $B_r/d^3$) in Fig.~\ref{sm-distance-magnet-diamond}. In Panel (b), the simulation used $B_r = 1.4\cdot(400/700)^3 \approx 0.26$ T and $d = 400~\mu$m. From Eqn.~\ref{sm-lev-height-eqn}, we obtain $d = 560~\mu$m. In Panel (c): the simulation used $B_r = 1.4\cdot(500/700)^3 \approx 0.51$ T and $d = 500~\mu$m. From Eqn.~\ref{sm-lev-height-eqn}, we obtain $d = 416~\mu$m. In Panel (d), the simulation used $B_r = 1.4$ T and $d=700~\mu$m. From Eqn.~\ref{sm-lev-height-eqn}, we obtain $d = -100~\mu$m, so above the diamond bottom surface.\\

The simulation in Panel (c) using $B_r \approx 0.51$ T and $d=500~\mu$m gives the closest match to the distance as predicted by the levitation height. These results also suggest that the levitated magnet might be partially demagnetized, as $B_r = 1.4$ T gives an unrealistic value for the magnet-diamond distance.\\

\subsection{Effect of mechanical oscillations on ODMR signal}
\begin{figure*}[!b]
\centering
\includegraphics[]{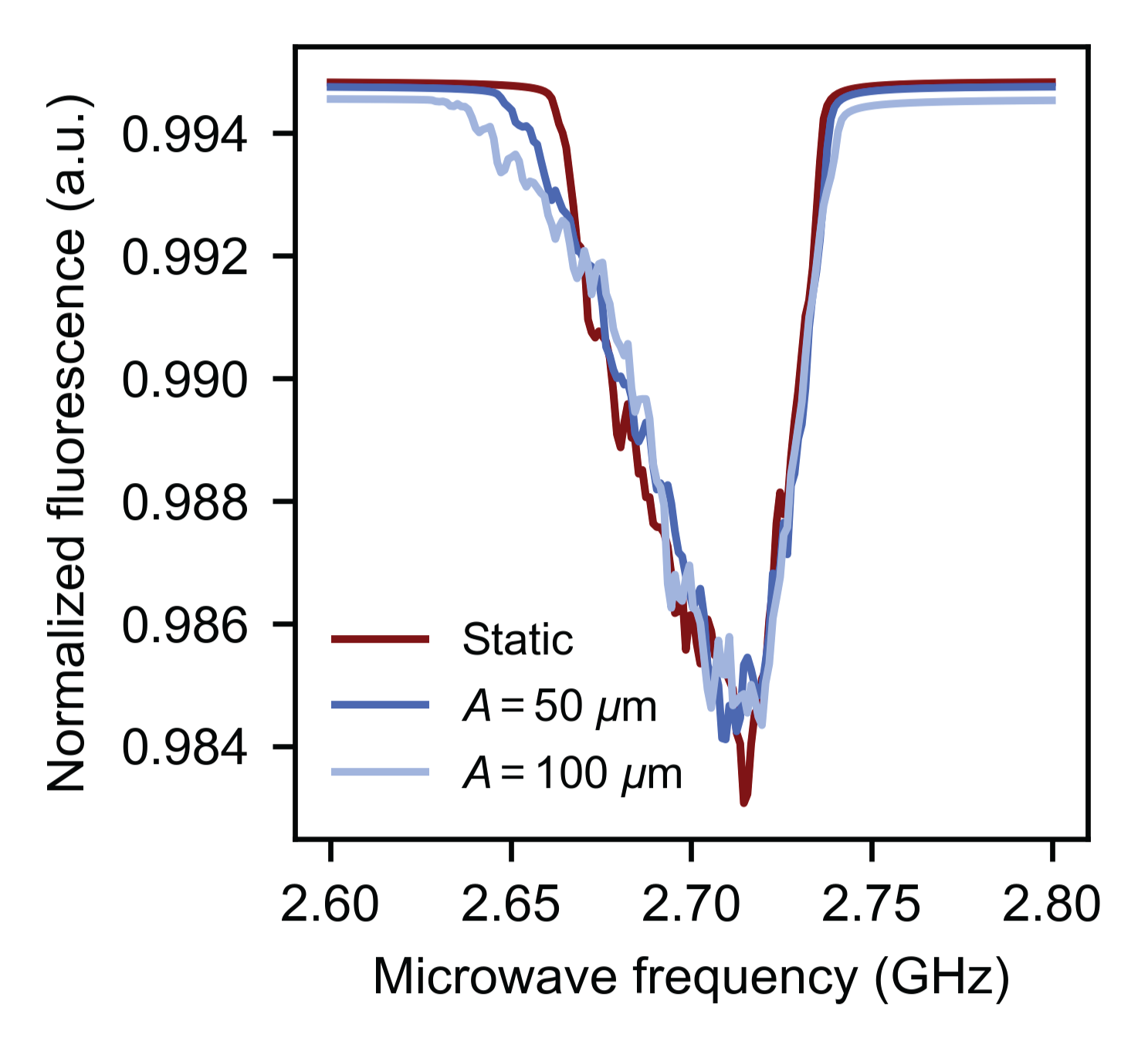}
\caption{\textbf{Magnet-amplitude-induced resonance broadening.} Simulation of the $\ket{0} \leftrightarrow \ket{-1}$ transition for an ensemble of NV spins subject to an external field $B_0 = 8$ mT and the field of a levitating 250 $\mu$m cubic magnet, whose center of mass is at $\vec{r} = (0,0,-700)~\mu$m below the diamond bottom surface. The curves correspond to the motional amplitude of the $\omega_Z$-mode at 0 $\mu$m (red), 50 $\mu$m (dark blue) and 100 $\mu$m (light blue). For both 50 and 100 $\mu$m amplitude, the magnet oscillation produces negligible additional broadening relative to the static case.}
\label{sm-odmr-motion-broadening}
\end{figure*}

The numerical model allows for movement of the levitating magnet when calculating the signal $I$ for an ensemble. For this, we assume that the mechanical frequency is many orders of magnitude lower than the spin transition frequency (GHz) and the Rabi spin dynamics (MHz), such that we can treat the motion of the magnet quasi-statically. Under this assumption, we can calculate the steady-state density matrices $\rho_j^\text{ss}$ for a given magnet displacement, as the spin dynamics is not notably changed by the magnet over the MHz timescale of the spins. We calculate the signal subject to an oscillating magnet by averaging the resulting time trace for a number of phases $N_\phi$ over the motion of the magnet, assuming the measurement integration time is at least several cycles of the motion, and frequency and amplitude do not change: 
\begin{equation}
    \bar{I}(f_\text{MW}) = \frac{1}{N_\phi} \sum_\phi I(f_\text{MW}, z_m=A\cos\phi)
\end{equation}
with $N_\phi$ the number of phases we average over, $A$ the amplitude and $\phi$ the phase of the mechanical oscillation. We note from Fig.~\ref{sm-odmr-motion-broadening} that for both $A=50~\mu$m and $A=100~\mu$m the extra inhomogeneous broadening of the ODMR signal due to the motion is modest. Additionally, from the camera we observe that the amplitude is smaller than $50~\mu$m. In the numerical model, we will therefore use a static magnet, as the simulation of the oscillating magnet takes $N_\phi$ times longer.

\subsection{Spin-based motion readout with MW tone}
\begin{figure*}[!b]
\centering
\includegraphics[width=0.95\textwidth]{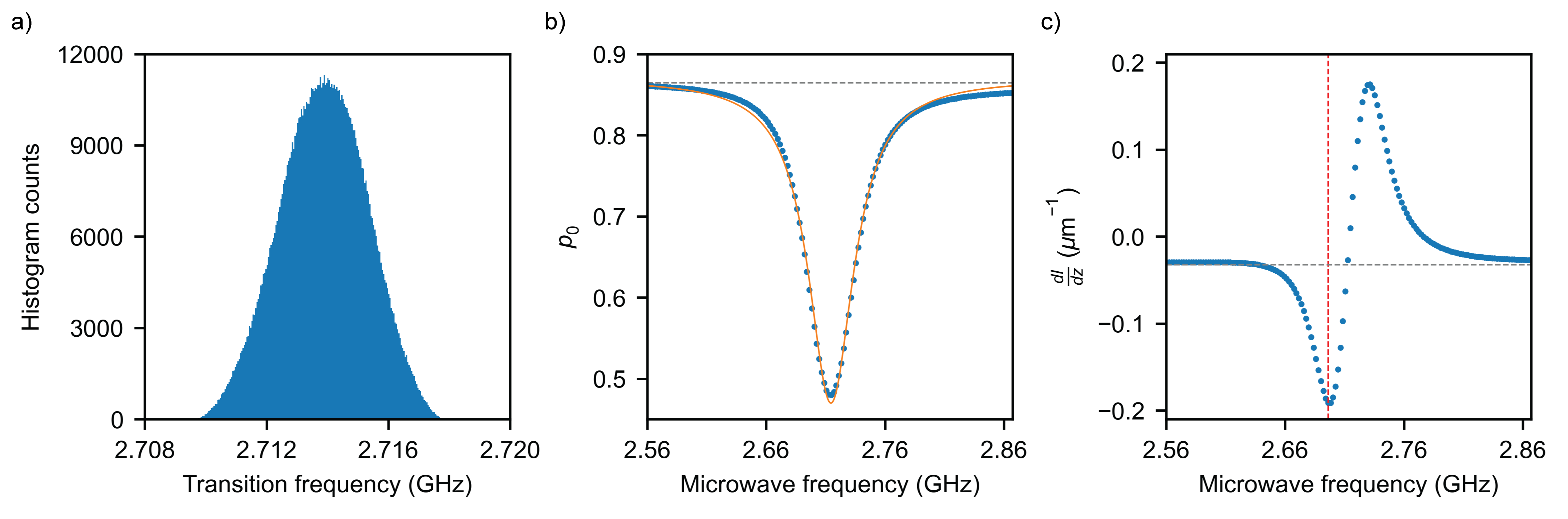}
\caption{\textbf{ODMR displacement detection.} Simulation of the ODMR response of an NV spin ensemble to the magnetic field of a static, levitating 1 $\mu$m-diameter spherical magnet placed at position $\vec{r} = (0,0,-2.5)~\mu$m with respect to the spin ensemble. A 70 nm cubic diamond with an NV center concentration of 16 ppm~\cite{acosta_diamonds_2009} is uniformly optically excited. 
\textbf{a)} Histogram of transition frequencies for the $\ket{0} \leftrightarrow \ket{-1}$ transition. 
\textbf{b)} Average population $p_0$ of the $\ket{0}$ state as a function of MW frequency of the driving field. Blue points show the simulated average population of the $\ket{0}$ state, proportional to the fluorescence signal, and the orange curve is a Lorentzian fit. The gray dashed line indicates the off-resonant $\ket{0}$ state population, where $p_0 < 1$ due to spin mixing. Exactly on resonance, $p_0 = 0.5$ is expected without spin mixing. However, due to finite spin mixing, $p_0$ drops just below 0.5. The ODMR resonance depth is relatively large in comparison to the 250 $\mu$m cubic ferromagnet simulation because we increased the angular Rabi frequency $\Omega_\pm$ by a factor of 10 such that $\Omega_\pm/\gamma_\text{laser} = 10$. Note that the linewidth is larger than in Panel (a), as the ODMR resonance is power broadened by the MW drive with Rabi frequency $\Omega_\pm/2\pi = 10$ MHz.
\textbf{c)} ODMR displacement response $dI/dz$ as a function of the MW tone frequency. The red dashed line indicates the MW frequency that maximizes $|dI/dz|$. The gray dashed indicates the finite, off-resonant $|dI/dz|$ due to spin mixing.
}
\label{sm-maximum-dsdz}
\end{figure*}

The motion of the magnet, e.g. along the $Z$-axis, can be read out via the spin ensemble by measuring the change in fluorescence induced by the displacement of the magnet, while sending a MW tone at frequency $f_\text{MW}$, such that the displacement response of the signal,
\begin{equation}
    \frac{dI}{dz} \propto \frac{\partial I}{\partial f_\text{MW}} \frac{\partial f_\pm}{\partial B} \frac{\partial B}{\partial z}.
\end{equation}
is maximal. The dependencies are:
\begin{equation}
    z_m(t) \rightarrow \bm{B_j}(t) \rightarrow f_{\pm,j}(t) \rightarrow \Delta_{\pm,j}(t) \rightarrow \rho_{j}^\text{ss}(t) \rightarrow p_{0,j}(t) \rightarrow I_j(t)    
\end{equation}
In the regime of weak transverse field, the MW frequency for which $|dI/dz|$ is maximized is equivalent to the MW frequency for which $|\partial I/\partial f_\text{MW}|$ is optimized, as shown in Fig. \ref{sm-maximum-dsdz}. Moreover, $\partial f_\pm/\partial B = \gamma_e$ is approximately equal to the gyromagnetic ratio in this regime.\\

However, for stronger transverse field, the expression for $\partial f_\pm/\partial B$ is more complicated (see Eqn. \ref{trans-freq-2nd-order}). First, at some transverse field magnitude the (positive) non-linear Zeeman corrections to the $f_-$ transition frequency can offset the (negative) linear term for certain NV center orientations, resulting in a minimal $|\partial f_-/\partial B|$. As we consider a finite-size ensemble experiencing a magnetic field gradient, $\partial f_-/\partial B$ of the ensemble is still finite. The minimum can, for example, be observed in the lowest-frequency transition branch in Fig.~\ref{sm-transition-freqs}.\\

Second, the displacement of the magnet does not only shift the mean transition frequency for strong fields but can also change the shape of the distribution. As a result, the frequencies that maximize $|\partial I/\partial f_\text{MW}|$ and $|dI/dz|$ are not necessarily the same. Therefore, to maximize $|dI/dz|$, we sample spins, calculate the width of the distribution of transition frequencies, run a coarse sweep of MW frequencies in that range to find the maximal $|dI/dz|$ and then run a fine sweep around that frequency to determine more precisely $f_\text{MW}$ for which $|dI/dz|$ is maximal. We calculate $dI/dz$ via:
\begin{equation}
    \frac{dI}{dz} \approx \frac{I(z+\delta z) - I(z-\delta z)}{2\delta z}
    \label{sm-def-derivative}
\end{equation}
with $\delta z$ small compared to the magnet-diamond distance.

\subsection{Spin-based motion readout without MW tone}
The magnet displacement can also be read out via the spin ensemble without the MW tone by measuring the change in fluorescence signal induced by the displacement of the magnet via the spin mixing. The displacement causes a change in transverse field $B_\perp$, which changes the mixing of the eigenstates. Since the fluorescence signal $I$ is dependent on the $\ket{0}$ state population, the displacement of the magnet thus still results in change in fluorescence. We have:
\begin{equation}
    \frac{dI}{dz} \propto \frac{\partial I}{ \partial B_\perp}\frac{\partial B_\perp}{\partial z}
\end{equation}
The dependencies without MW tone are:
\begin{equation}
    z_m(t) \rightarrow \bm{B_j}(t) \rightarrow \rho_{j}^\text{ss}(t) \rightarrow p_{0,j}(t) \rightarrow I_j(t)    
\end{equation}
We calculate the signal $I$ using the static Hamiltonian (see Eqn. \ref{SM-hamiltonian}) and calculate $|dI/dz|$ via Eqn. \ref{sm-def-derivative}. To illustrate the change in fluorescence signal $I$ via spin mixing, the $\ket{\psi_0}$ eigenstate up to second-order perturbation is given by:
\begin{equation}
    \ket{\psi_0} \approx \ket{0} - \frac{\gamma_e B_\perp / \sqrt{2}}{D+\gamma_e B_{||}}\ket{+1} - \frac{\gamma_e B_\perp / \sqrt{2}}{D-\gamma_e B_{||}}\ket{-1},
\end{equation}
and its $\ket{0}$ state composition by:  
\begin{equation}
    |\braket{0|\psi_0}|^2 \approx 1 - \frac{\gamma_e^2 B_\perp^2}{2}\Bigg( \frac{1}{(D+\gamma_e B_{||})^2} + \frac{1}{(D-\gamma_e B_{||})^2} \Bigg).
\end{equation}
Bringing the magnet closer and thus increasing $B_\perp$, results in a lower $\ket{0}$ state composition of $\ket{\psi_0}$ and a higher $\ket{0}$ state composition of $\ket{\psi_\pm}$. As optical pumping preferentially populates the $\ket{0}$ state, spin mixing modifies the steady-state population and fluorescence signal.\\

Initially, for weak transverse field, bringing the magnet closer and thus increasing $B_\perp$ enhances the fluorescence response $\partial I/\partial B_\perp$. However, this response eventually reaches a maximum when spin mixing saturates, after which further increasing $B_\perp$ results in progressively smaller changes in the $\ket{0}$ state population. At the same time, bringing the magnet closer also increases the magnetic field gradient $\partial B_\perp/\partial z$. Although this improves the displacement sensitivity, it cannot compensate for the decrease in fluorescence response $\partial I/\partial B_\perp$ anymore for strong enough $B_\perp$. Although detection without MW tone is less sensitive than detection with MW tone, it might be beneficial in some cases to not use a MW tone.

\subsection{Photon shot noise limited detection sensitivity}
In order to calculate the detection sensitivity limit from the photon shot noise of a single-photon counter, we express the normalized ODMR signal $I$ in a photon count rate:
\begin{equation}
    R = R_0I + R_\text{dark}
\end{equation}
with $R$ the detected photon count rate, $R_0$ the maximum detectable photon count rate and $R_\text{dark}$ the dark count which we set to 0. For a Poissonian photon distribution, we know that noise on the normalized signal $I$ is thus: 
\begin{equation}
    \eta_I = \frac{\sqrt{R_0I}}{R_0},
\end{equation}
and for the displacement sensitivity along the $Z$-axis we thus have:
\begin{equation}
    \eta_Z = \frac{\sqrt{R_0I}}{R_0 |dI/dz|},
\end{equation}
The photon rate is set by the number of spins in the focal spot volume $V$ with NV concentration $c_\text{NV}$, and the photon rate per spin $r_\text{NV}$, which depends on optical excitation intensity and collection efficiency. We therefore have:
\begin{equation}
    R_0 = \min(Vc_\text{NV}r_\text{NV}, R_\text{max})
\end{equation}
with $R_\text{max}$ the detector ceiling. We set a value for $R_\text{max}$ and calculate the minimal volume to reach that rate. By doing this, we minimize inhomogeneous broadening over the sample, which would deteriorate the sensitivity. To determine whether the sensitivity is low enough to resolve the zero-point motion of the magnet along the $Z$-axis, we calculate the measurement imprecision in terms of mechanical quanta~\cite{aspelmeyer_cavity_2014, rossi_measurement-based_2018}:
\begin{equation}
    n_\text{imp} = \frac{\bar{S}_{ZZ}^\text{imp}}{8z_\text{zpm}^2/\Gamma_Z},
\end{equation}
where $\bar{S}_{ZZ}^\text{imp} = 2\eta_Z^2$ is the symmetrized single-sided displacement-imprecision power spectral density, $\Gamma_Z = \Omega_Z/Q$ the mechanical linewidth, and $z_\text{zpm} = (\hbar/(2 m \omega_Z))^{1/2}$ the zero-point motion amplitude of the $\omega_Z$-mode.

\section{Setup characterization}\label{sm-sec-setup-characterization}
\begin{figure*}[h]
\centering
\includegraphics[width=0.5\textwidth]{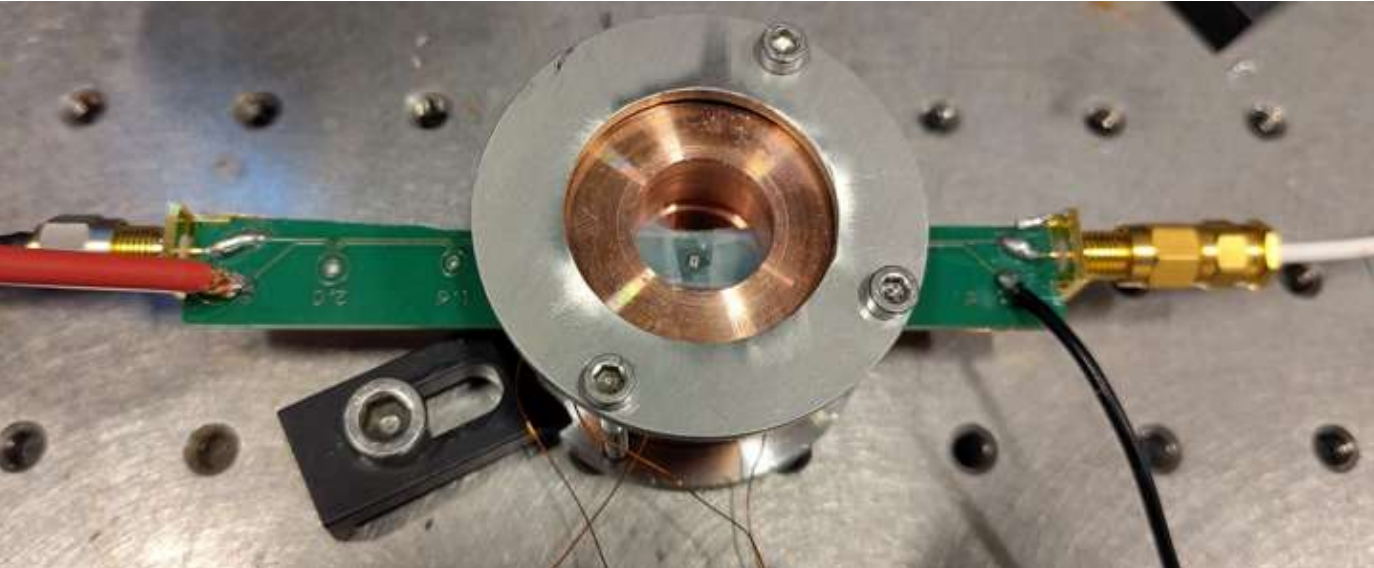}
\caption{\textbf{Experimental setup.} Photograph of the experimental setup showing the printed circuit board (green) with the magnetic Paul trap, SMA connectors (gold, outer ends) and Helmholtz coils (copper).}
\label{sm-experimental-setup}
\end{figure*}

The magnetic Paul trap is printed on a circuit board (PCB) with two transmission lines. The transmission lines produce a set of concentric loops of various diameters, of which we use the 1.4 mm inner diameter, measured for the inner loop. For the transmission line of the inner loop we attach SMA connectors at outer ends of the PCB, allowing us to attach a bias tee that combines the quasi-dc trap signal (160-180 Hz) with the microwave signal (2-4 GHz). The transmission of the bare PCB is, given that the PCB design was not optimized for impedance matching, still relatively good, with losses not exceeding 3 dB over the practical frequency domain for NV centers. The PCB itself is held in place by a mount that sandwiches the PCB between the two copper bobbins of the Helmholtz coils. Once assembled, the holder is clamped to the optical table, as shown in Fig. \ref{sm-experimental-setup}.   

The optical measurements can be affected by the heat dissipation in the Helmholtz coils and the trap, leading to fluctuations in the fluorescence signal of the NV centers. The trap current of the outer loop is approximately twice as large as the current that runs through the inner loop. Around 2 A of current on the outer loop starts to cause significant heating. In experiment, we maximize the current to 1.5 A, reducing the heat load. For the Helmholtz coils, the heating causes optical signal fluctuations around current values of 300 mA and above. In general, we set the current of the top coil higher than that of the bottom coil, to force the particle up against gravity. The maximum current was set to 230 mA. Lastly, there is the heating effect by intense microwaves. The microwave amplifier allows for amplification up to 42 dBm. At strong microwave fields (typically above 25 dBm), we reduce the duty cycle of the microwave signal to 10\%, further preventing too much heat in the experiment.\\

\begin{figure*}[h]
\centering
\includegraphics[width=0.5\textwidth]{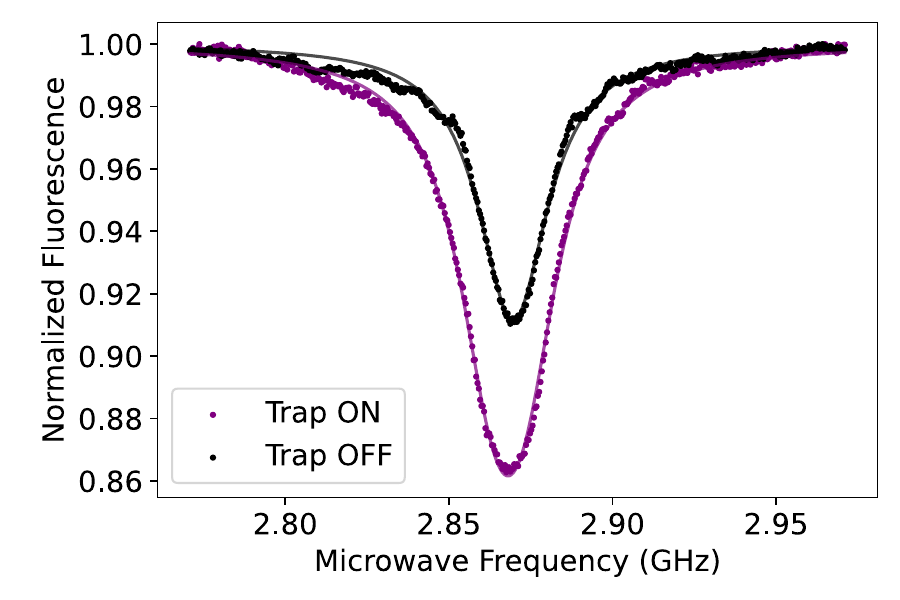}
\caption{\textbf{Effect of trap magnetic field on ODMR resonance.} The ODMR resonance measured when the trap field $\vec{B_1}$ is on, is broadened relative to when the trap field is off.}
\label{sm-trap-broadening}
\end{figure*}

The operation of the magnetic Paul trap introduces an oscillating magnetic field $B_1(t)$. The influence of that field on the NV centers can be measured by comparing ODMR spectra with the trap on and off. Fig. \ref{sm-trap-broadening} shows that there is a broadening of the ODMR spectrum due to the trap field. The convolution of the time-averaged field with a Lorentzian lineshape allows us to fit the measured data and extract a field amplitude, using the fit function: 
\begin{equation}
I(f) = 1-\frac{C_\text{ODMR}}{\pi}\int_{0}^{2\pi}\frac{(\frac{1}{2}\Gamma)^2}{(f-f_0-\gamma_e B_1 \cos(\theta)\sin(2\pi ft))^2 + (\frac{1}{2}\Gamma)^2}.
\end{equation}
Here, $C_\text{ODMR}$ is the ODMR contrast, and $\theta$ is the angle of the NV axis with the magnetic field, which is $\sim$ 54.5$^{\circ}$. The modulation amplitude in frequency $\Delta f$ is 7.2 $\pm$ 0.2 MHz and gives an approximate field amplitude given by $B_1 = \Delta f/\gamma_e \cos(\theta)$, of $0.44 \pm 0.01$ mT. 

\section{Magnet-diamond distance}
\begin{figure*}[h]
\centering
\includegraphics[width=0.5\textwidth]{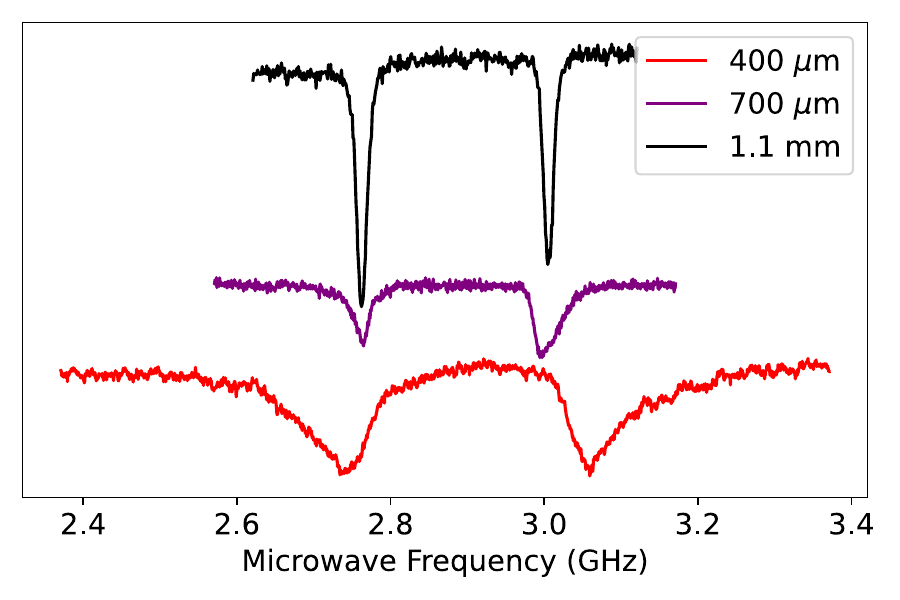}
\caption{\textbf{Distance-dependent resonance broadening.} For decreasing distance between the center of mass of the magnet and the diamond surface, the ODMR resonance broadens due to increasing magnetic field gradient over the focal volume.}
\label{sm-broadening-distance}
\end{figure*}

The local magnetic field induced by the presence of the levitating magnet scales rapidly with distance ($\sim r^{-3}$). This is evidenced by the ODMR spectra that we have measured for three distances (400 $\mu$m, 700 $\mu$m and 1.1 mm) between the diamond surface and the plane of the magnetic Paul trap (and thus the center of mass of the magnet), as shown in Fig. \ref{sm-broadening-distance}. Besides a shift of the position of the minimum of the ODMR resonance, there is also significant broadening for the closest distance, as magnetic field gradients scale with the amplitude of the field itself. 

\section{Frequency-domain analysis of magnet-spin interaction}
The harmonic oscillations of the levitating magnet produce local magnetic field oscillations at the NV center. As a result, the transition frequencies of the NV center electron spin are modulated at the oscillation frequency $\omega_m/2\pi$ of the magnet. When we observe the NV center fluorescence with a fixed microwave excitation, around the slope of the ODMR resonance, the sensitivity to the motion is maximized. In the linear regime of the ODMR resonance, the fluorescence fluctuations are proportional to the amplitude of the magnetic field oscillation: $\Delta I \propto B(\omega_m)$.\\ 

\begin{figure*}[h]
\centering
\includegraphics[width=0.5\textwidth]{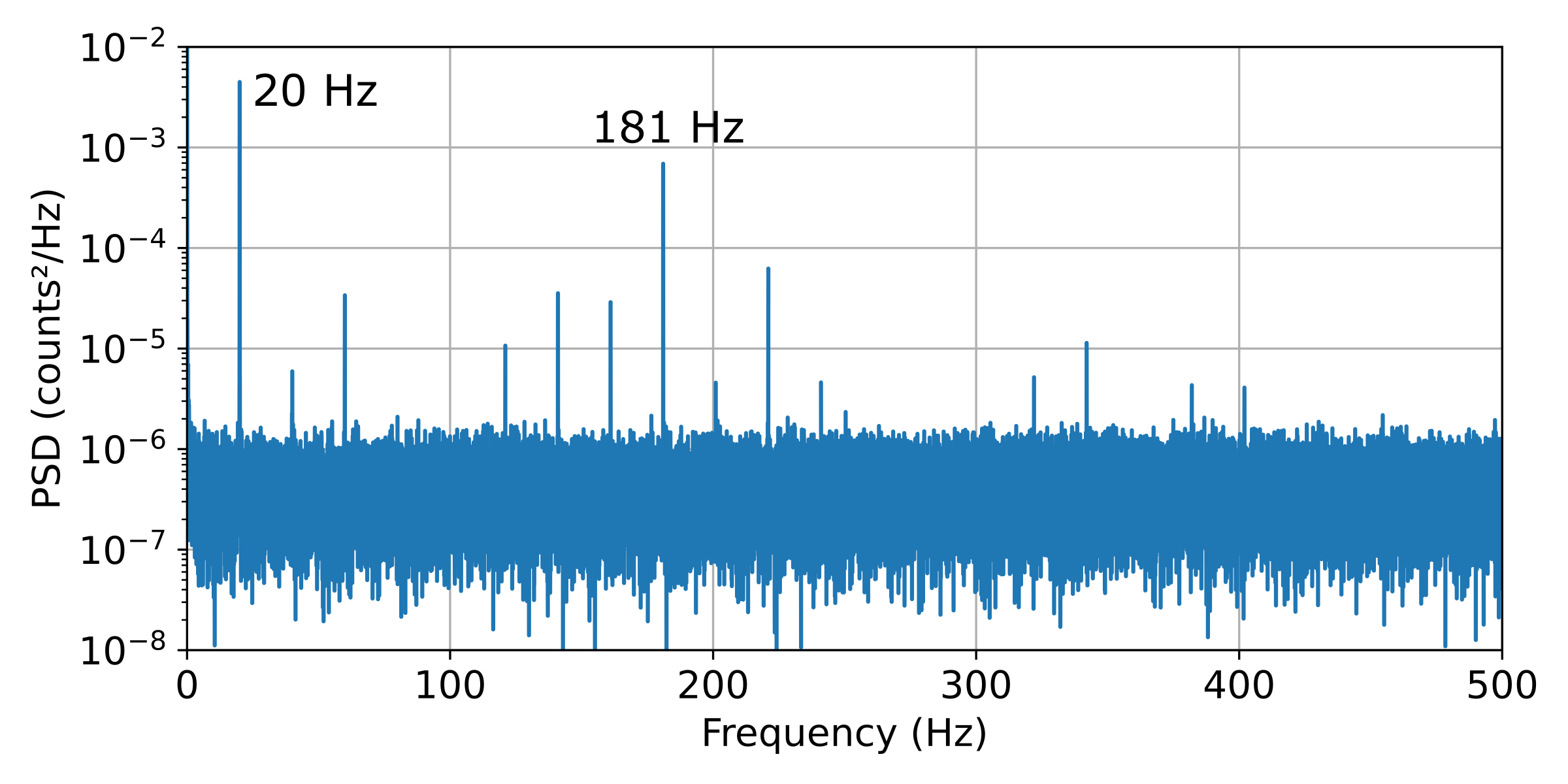}
\caption{\textbf{Spectrum of modulated fluorescent signal.} The frequency domain of the fluorescence signal shows the modulation of the fluorescence by the mechanical resonance frequency in the $Z$-direction at $\omega_Z/2\pi = 20$ Hz, and the frequency of the trap field $\vec{B}_1$ at $f_\text{trap} = 181$ Hz.}
\label{sm-spectrum-FFT}
\end{figure*}

Since our detection is not sensitive enough to resolve the undriven mechanical motion, we apply a mechanical drive through the outer coil of the magnetic Paul trap with a function generator. The weakly oscillating voltage is then boosted together with the trap signal. We tune the driving frequency to the resonance of the selected eigenmode of the magnet, and we monitor the FFT spectrum of the fluorescence from the NV centers while driving spin transitions on the steep slope of the ODMR resonance. An example of such a spectrum, with a mechanical drive of $\omega_Y/2\pi$ = 20 Hz is shown in Fig. \ref{sm-spectrum-FFT}. Apart from a peak at the mechanical driving frequency, we also observe a peak at the trap frequency, which is due to the oscillating trap field, in this particular case at 181 Hz.\\

\begin{figure*}[h]
\centering
\includegraphics[width=0.5\textwidth]{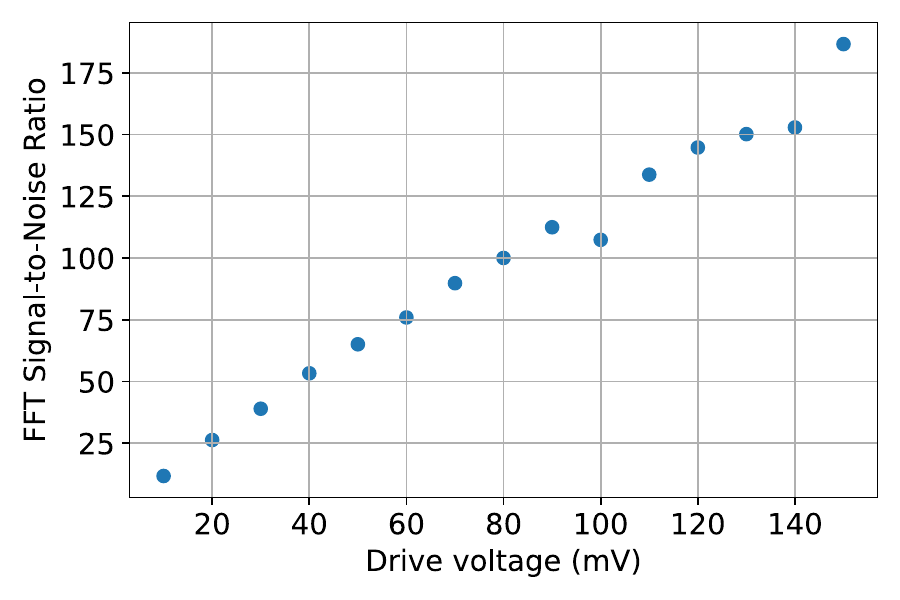}
\caption{\textbf{Response of FFT signal to drive.} The signal-to-noise ratio of the fluorescence modulation at the mechanical resonance frequency in the FFT increased linearly with the driving voltage. The driving voltage is converted in a current through the trap, which induces a magnetic force on the levitating magnet.}
\label{sm-FFT-drive}
\end{figure*}

In the linear regime of the trap potential, the displacement of the magnet scales linearly with the applied force. With the typical driving voltages we apply, the response on the fluorescence is predominantly linear, as evidenced by the linear slope in Fig. \ref{sm-FFT-drive}. 

%$F \propto B_{drive}$)

\newpage
\section*{References}

\bibliography{references}